\documentclass[journal]{IEEEtran}
\usepackage{acronym}
\usepackage{bm}
\usepackage{booktabs}
\usepackage{tabularx}
\usepackage{stfloats}
\usepackage{siunitx}
\DeclareSIUnit{\atm}{atm}
\DeclareSIUnit{\bar}{bar}
\DeclareSIUnit\angstrom{\text{\AA}}
\newcommand{\tcolon}{\mathord{:}} 
\normalsize
\usepackage{amsmath,amssymb,amsfonts}
\usepackage{amsthm}
\newtheorem{lemma}{Lemma}
\usepackage{setspace} 
\usepackage{mathtools}
\usepackage{color}
\usepackage{array}
\usepackage[version=4]{mhchem}
\usepackage{float}
\usepackage{soul}
\usepackage{stackrel}
\usepackage{epstopdf}
\usepackage{url}
\usepackage{cite}
\usepackage{tikz}
\usetikzlibrary{automata,arrows,positioning,calc}
\usepackage{bigints}
\usepackage{bbm}
 \usepackage{dsfont}
 \newcolumntype{L}[1]{>{\raggedright\arraybackslash}m{#1}} 
\newcolumntype{C}[1]{>{\centering\arraybackslash}m{#1}}  
\ifCLASSINFOpdf
\else
\fi

\acrodef{1D}{one-dimensional}
\acrodef{2D}{two-dimensional}
\acrodef{3D}{three-dimensional}
\acrodef{MOST}{Monin-Obukhov similarity theory}
\acrodef{MC}{molecular communication}
\acrodef{HIPV}{herbivore-induced plant volatile}
\acrodef{VOC}{volatile organic compound}
\acrodef{MeSA}{methyl salicylate}
\acrodef{TX}{transmitter}
\acrodef{RX}{receiver}
\acrodef{FDM}{finite difference method}
\acrodef{API}{application programming interface}
\acrodef{CIR}{channel impulse response}
\acrodef{CEI}{coverage effectiveness index}
\acrodef{PDE}{partial differential equation}
\acrodef{ODE}{ordinary differential equation}
\acrodef{HS-SPME}{head space solid-phase microextraction}
\acrodef{SPME}{solid-phase microextraction}
\acrodef{IS}{internal standard}
\acrodef{CFL}{Courant-Friedrichs-Lewy}
\acrodef{AERMOD}{American Meteorological Society/Environmental Protection Agency Regulatory Model}

\begin{document}

\title{Molecular Communication for Agriculture: Channel Modeling and Deployment Strategies for Nature-Inspired Pest Control}
\author{
    Fardad Vakilipoor,
    Nora Hirschmann,
    Bastian Heinlein,
    Julian Schladt,\\
    Annette Reineke,
    Robert Schober,
    Kathrin Castiglione, and
    Maximilian Schäfer
    \\
\thanks{This paper was presented in part at the 12th ACM International Conference on Nanoscale Computing and Communication~\cite{vakilipoor2025mc} [DOI: 10.1145/3760544.3764142].}
\thanks{Fardad Vakilipoor, Nora Hirschmann, Bastian Heinlein, Robert Schober, Kathrin Castiglione, and Maximilian Sch\"afer are with Friedrich-Alexander-Universität Erlangen-Nürnberg, Germany (e-mail: fardad.vakilipoor@fau.de).} 
\thanks{Bastian Heinlein is also with Technische Universität Darmstadt, Darmstadt, Germany.}
\thanks{Julian Schladt and Annette Reineke are with Hochschule Geisenheim University, Geisenheim, Germany.}}

%
%

\markboth{Vakilipoor \MakeLowercase{et al.}: MC for Agriculture: Channel Modeling and Deployment Strategies for Nature-Inspired Pest Control}%
{Vakilipoor \MakeLowercase{\emph{et al.}}}

\maketitle

\begin{abstract}
In agriculture, \ac{MC} is envisioned as a framework for addressing critical challenges such as smart pest control. While conventional approaches mostly rely on synthetic plant protection products, posing high risks for the environment, harnessing plant signaling processes can lead to innovative approaches for nature-inspired sustainable pest control.
In this paper, we consider a system where \acp{HIPV}, specifically \ac{MeSA}, are encapsulated into microspheres deployed on plant leaves. The release of \ac{MeSA} from the microspheres, acting as \acp{TX}, supports pest deterrence and antagonist attraction, providing an eco-friendly alternative to synthetic plant protection products.
Based on experiments, we investigate the \ac{MeSA} release kinetics and obtain an analytical model for describing the concentration of \ac{MeSA} in space and time. To describe the propagation of \ac{MeSA} in farming environments, we formulate a \ac{3D} advection-diffusion equation, incorporating a time-varying wind field and eddy diffusion coefficients derived from meteorological data. 
To incorporate realistic wind parameters, the meteorological data were collected from an \ac{API} corresponding to specific dates and locations in Germany.
To evaluate the \ac{MeSA} distribution in the environment, we introduce the \ac{CEI}, defined as the time-averaged fraction of volume in which the \ac{MeSA} concentration exceeds a given threshold, and analyze it across different \ac{MeSA} deployment scenarios. Our results show that placing the microspheres at the corners of the considered deployment region and releasing during periods of weaker convective mixing, which are typical for night times, yields the highest coverage, whereas midday release and strongly windy days are unfavorable. To make the complete set of results accessible, we developed a web-based application that allows practitioners and researchers to explore the \ac{CEI} for different combinations of location, date, ground boundary, \ac{TX} arrangement, and release time. This analysis offers valuable guidance for the practical design of microspheres and their deployment aimed at enhancing coverage and, consequently, improving the attraction of antagonistic insects for protecting crop fields.
\end{abstract}
\acresetall
\IEEEpeerreviewmaketitle
\section{Introduction}
\Ac{MC} is a bio-inspired communication paradigm where information is encoded into the properties of molecules~\cite{Nakano2024}. It has evolved since the early 2000s~\cite{Akyildiz2008} into diverse applications spanning nanotechnology, biomedicine, and agriculture~\cite{Farsad2016,CAMconf,FELICETTI201627,SCAZZOLI2024100510}. \Ac{MC} systems are characterized by their operating scale and propagation medium; for instance, biomedical applications such as targeted drug delivery typically operate at microscopic scales within liquid environments, governed by diffusion and flow~\cite{Jamali2019,Lukasclosed}.

In environmental and agricultural systems, \ac{MC} spans multiple scales and media: at the cellular level bioelectrical signaling and plasmodesmata facilitate \ac{MC}~\cite{Ruzzante2023}, and at the soil scale, pore-water transport governing nutrient cycling and plant-microbe interactions are employed~\cite{Faure2009,SharifiPLANTS}. A major and underexplored regime is the macroscopic, atmospheric scale (meters to tens of meters), where turbulent transport dominates volatile propagation~\cite{Aktas_odor} and offers broad spatial coverage through natural wind.

A particularly compelling application of agricultural \ac{MC} is pest control. Pests threaten global food security~\cite{CurtisPESTLOSS}, yet conventional pesticides are increasingly unsustainable~\cite{BAKER2020104095}. Systemic pesticides, such as neonicotinoids, harm non-target insects, including pollinators and natural enemies of pests~\cite{Douglasagroecosystem,Pisa2015}. Moreover, resistance against pesticides has been documented in over 500 insect species, promoting higher doses and new types of pesticides, which compounds environmental and economic costs~\cite{SPARKS2015122}.
These drawbacks motivate sustainable alternatives: plants naturally communicate through \acp{VOC} such as \acp{HIPV} to defend against stressors~\cite{Baldwin2006,Aktas_odor}, and \acp{HIPV}, such as \ac{MeSA}, repel pests while attracting antagonists~\cite{Heil2010,Turlings2018}. Harnessing these pathways through \ac{MC} enables a bio-inspired, ecosystem-compatible pest-management paradigm.

\Ac{HIPV} production is a defense strategy, termed tritrophic signaling, in which attacked plants emit volatile blends that recruit natural enemies of herbivores to suppress pest populations~\cite{Turlings2018}. This response is triggered by mechanical damage and insect saliva during herbivore feeding~\cite{Howe2008}, with the emitted blend varying across plant species and even crop varieties~\cite{Degen2004}.
Once emitted, volatiles are carried by wind and mixed by turbulence; as the plume travels, it dilutes, so the signal is strongest near the source and weaker and patchier farther away~\cite{Aartsma2017}. This dispersal depends strongly on the atmospheric conditions, ranging from directed transport under calm conditions to unpredictable spreading under unstable, convective weather~\cite{pasquill1983atmospheric}.

\begin{figure}
\centering
\includegraphics[width=0.85\linewidth]{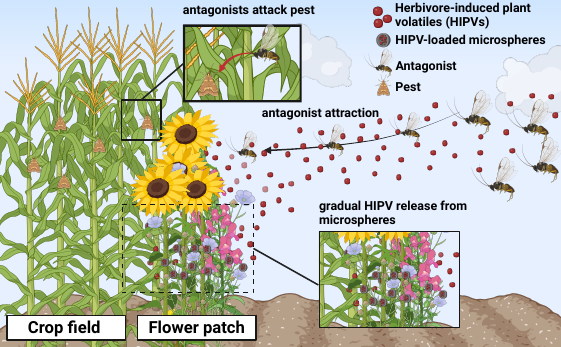}
\caption{\small Schematic overview of the considered nature-inspired pest-control
approach. Microspheres deployed on plant leaves act as \acp{TX} of \acp{HIPV}
to attract antagonists in the environment (Created with BioRender.com).}
\label{fig:Story}
\end{figure}

Natural enemies of herbivores, such as parasitoid wasps, rely on \ac{HIPV} signals for pest localization, requiring volatile concentrations to exceed thresholds that trigger their behavioral response~\cite{vet1992ecology,Shiojiri2010}. However, since atmospheric dispersion creates spatially and temporally heterogeneous concentrations~\cite{Holopainen2013}, methods for ensuring threshold coverage across target areas are not available in practice.
To close this gap, we propose an \ac{MC} system that employs biodegradable microspheres as \ac{TX} systems, experimentally designed and characterized to release \ac{MeSA} with predictable kinetics (see Fig.~\ref{fig:Story}). 

Existing \ac{MC} research targeting agricultural applications focuses primarily on intracellular and airborne plant communication. For example, the authors of~\cite{Hamdan_InCel} investigated how plants increase photosynthesis through intracellular signaling. Similarly, the authors of~\cite{Hamdan_ComPlant} employed information-theoretic analysis to compare action potentials and mechanosensitive signals in chains of plant cells. The work in~\cite{Hughes_plant} modeled plant cell communication as a narrow escape problem, providing a mathematical framework for cellular information transfer. At the cellular level, the authors of~\cite{Ruzzante2023} investigated the influence of the number of plasmodesmata and their opening state on molecular transport in plants, addressing intercellular transport mechanisms but remaining confined to the cellular scale. The authors of~\cite{11534370} modeled plant action potentials under photoperiod stress using Hodgkin-Huxley dynamics, characterizing bioelectrical responses to environmental stimuli. In parallel, the authors of~\cite{11140467} developed a modular GrowBox design for precision monitoring of plant bioelectrical signals using machine learning classification, advancing measurement and diagnostic capabilities in controlled laboratory settings but not addressing field-scale volatile propagation.

At the field scale, the theoretical end-to-end \ac{MC} model for plant pheromone communication in~\cite{Unluturk_ETE} combines emission, wind-driven propagation, and Gaussian-puff reception, but assumes static turbulence and omits the impact of realistic and time-varying meteorology. Machine learning has been used to detect plant water stress via bioelectrical signals~\cite{Imen_Plant}, addressing monitoring rather than volatile propagation, while the ``internet of plants''~\cite{Bilgen:fungi:2024} targets fungal-symbiosis-based communication for energy harvesting rather than pest management.

In summary, prior \ac{MC} works on agricultural problems are largely theoretical, addressing either cellular/electro-chemical dynamics or field-scale pheromone models with static turbulence. No existing study combines (i) experimentally characterized \ac{HIPV} formulations and (ii) an analytical propagation model taking into account realistic, time-varying meteorology.

In this paper, we propose a practical \ac{MC} system for nature-inspired pest control, employing biodegradable microspheres that act as \acp{TX}, releasing \acp{HIPV}, i.e., \ac{MeSA}, from flower patches deployed next to crop plants in the field (see Fig.~\ref{fig:Story}). This approach serves multiple ecological and practical purposes in sustainable and organic farming, such as keeping the microspheres off the harvested crop while concentrating their deployment and maintenance in a single accessible patch, and leveraging flower patches that farmers already maintain to attract and sustain the targeted antagonists~\cite{su17052018,agriculture12091470}.
This paper focuses primarily on the experimental and theoretical modeling of the \ac{MeSA} release process as well as on the modeling of \ac{MeSA} propagation in the environment, while the modeling of the \ac{MeSA}-antagonist interaction is left for future work.

The main contributions of this paper can be summarized as follows:
\begin{itemize}
\item We propose an \ac{MC}-based approach for nature-inspired pest control, using \acp{HIPV} to enhance communication processes between plants, pests, and antagonists.
\item We experimentally design and characterize biodegradable microspheres acting as \acp{TX} for the release of \ac{MeSA} molecules into the environment. The release kinetics are characterized using the Korsmeyer-Peppas~\cite{KORSMEYER1981211} model.
\item We formulate a \ac{3D} \ac{PDE} for \ac{MeSA} propagation in the environment that incorporates (i) eddy diffusion derived from \ac{MOST}-based turbulence parameterizations~\cite{Monin1954} and (ii) advection determined by realistic meteorological data~\cite{Zippenfenig_Open-Meteo_com_Weather_API}.
\item We analytically solve the proposed \ac{PDE} for time-varying wind and anisotropic, time-varying eddy diffusion coefficients, obtaining a closed-form expression for the \ac{MeSA} concentration.
\item We introduce the \ac{CEI}, a metric quantifying the time-averaged fraction of volume where the \ac{MeSA} concentration exceeds a prescribed detection threshold, serving as a practical tool for evaluating deployment effectiveness and \ac{MeSA} coverage.
\item We develop a prototype interactive web-based application that enables agricultural practitioners and researchers to evaluate different microsphere deployment strategies, using geometry, location, and diurnal timing as degrees of freedom, and compare the \ac{CEI} across multiple locations in Germany.
\end{itemize}

Compared to its conference version~\cite{vakilipoor2025mc}, this paper advances the proposed framework in several directions: (i) we derive a closed-form channel model for \ac{MeSA} propagation under time-varying wind and anisotropic, time-varying eddy diffusion, eliminating the need for expensive numerical solvers; (ii) rather than assuming a parametric wind profile, we characterize the wind field and eddy diffusion coefficients based on real meteorological data via an \ac{API}, using K-closure theory with \ac{MOST}-based turbulence parameterizations; (iii) we account for both absorbing and reflective ground boundary conditions via the method of images; and (iv) the resulting computational efficiency enables a substantially broader performance evaluation across release times, dates, and locations, revealing that nighttime release consistently outperforms midday release. Finally, we provide an interactive web-based application~\cite{CEIApp} allowing the reader to explore the \ac{CEI} for any combination of the considered locations, dates, ground boundary conditions, \ac{TX} arrangements, and release times, and make the underlying \ac{CEI} simulation data available at~\cite{vakilipoor_2026_24157423}.

The remainder of this paper is organized as follows. Section~\ref{sec:agriMC} provides some background on agricultural \ac{MC}; Section~\ref{sec:hipvMC} introduces the \ac{HIPV}-based \ac{MC} system and the \ac{TX} design; Section~\ref{sec:system} derives the Reynolds-averaged advection-diffusion channel model; Section~\ref{sec:Analytical} presents its closed-form analytical solution under both studied ground boundary conditions and introduces the \ac{CEI} coverage metric; Section~\ref{sec:simulation} presents simulation results for different \ac{TX} arrangements, release times, dates, and locations; and Section~\ref{sec:conclusion} concludes the paper.
\begin{table*}[ht]
\centering
\caption{Examples of \ac{MC} in agricultural ecosystems.}
\label{tab:MC_Eg}
\begin{tabular}{|L{5.9cm}|C{1.4cm}|C{1cm}|C{1.3cm}|L{6.3cm}|}
  \hline
  \multicolumn{1}{|c|}{\textbf{Mechanism}} & 
  \textbf{\ac{TX}} &
  \textbf{RX} &
  \textbf{Channel} & 
  \multicolumn{1}{c|}{\textbf{Example}} \\
  \hline
  Plants under herbivore attack release \acp{HIPV} to warn neighboring plants, prompting defensive responses such as toxin synthesis. &
  Plant &
  Plant &
  Air &
  Tomato plants attacked by caterpillars release \ac{MeSA}, prompting nearby tomato plants to produce proteinase inhibitors to deter feeding~\cite{Rowen2017}. \\
  \hline
  Soil microbes release \acp{VOC} that enhance plant growth or immunity. &
  Microbe &
  Plant &
  Soil &
  \textit{Bacillus subtilis} in the soil releases 2,3-butanediol, stimulating maize roots to grow faster and resist fungal pathogens~\cite{Yi2016}.\\
  \hline
   Plants release repellent molecules to deter herbivorous pests. &
   Plant &
   Pest &
   Air &
   Soybean plants emit \ac{MeSA} when attacked, repelling \textit{Aphis glycines} (soybean aphids) from feeding on their leaves~\cite{chromatography}.\\
   \hline
   Plants emit attractant \acp{VOC} to draw antagonist insects that control pest populations. &
   Plant &
   Insect &
   Air &
   Maize plants damaged by caterpillars release linalool, attracting \textit{Trichogramma} wasps to parasitize caterpillar eggs~\cite{Fontana2011}.\\
    \hline
    Insects use pheromones to communicate mating or alarm signals. &
    Insect &
    Insect &
    Air &
     \textit{Aphis gossypii} (cotton aphids) release (E)-$\beta$-farnesene when threatened by lady beetles, signaling other aphids to disperse from plants~\cite{Jianwei}.\\
     \hline
     Mycorrhizal fungi release molecules to initiate symbiotic relationships with plant roots, enhancing nutrient uptake. &
     Fungus &
     Plant &
     Soil &
     \textit{Rhizophagus irregularis} releases lipochitooligosaccharides, stimulating \textit{Medicago truncatula} roots to form mycorrhizal connections for enhanced phosphorus uptake~\cite{Maillet2011}.\\
     \hline
\end{tabular}
\end{table*}
%
\section{Agricultural \ac{MC} Systems}
\label{sec:agriMC}

Before we describe the considered \ac{HIPV}-based \ac{MC} system in Section~\ref{sec:hipvMC}, we provide an overview of agricultural applications of \ac{MC}. 
Agricultural fields are complex ecosystems where different entities such as plants, microbes, and animals interact through physical, chemical, and biological signals. These interactions between different biological entities, i.e., \acp{TX} and \acp{RX}, over different types of channels are facilitated by \ac{MC}. In the following, we briefly discuss the components of agricultural \ac{MC} systems. 

In agricultural \ac{MC} systems, \textbf{\acp{TX}} may include plants, microbes, fungi, or insects that emit molecular signals to transmit information~\cite{Aktas_odor}.
Plants under herbivore attack emit \acp{HIPV}, such as \ac{MeSA}, to signal distress and repel pests~\cite{Heil2010,MERCER2020105279}. Soil microbes, like the \textit{Bacillus} species, release \acp{VOC} that promote plant growth or inhibit pathogens~\cite{Ryu2003}. Mycorrhizal fungi exude signaling molecules, such as lipochitooligosaccharides, to establish symbiotic relationships with plant roots~\cite{Olde2014}. Insects, such as aphids, secrete alarm pheromones like (E)-$\beta$-farnesene to warn conspecifics of danger~\cite{Dewhirst2010}. 
    
\textbf{\Acp{RX}} may include, for example, plants, pests, and antagonists that detect and decode molecular signals, thereby triggering behavioral or physiological responses. Plants, such as maize, perceive \acp{HIPV} from attacked neighbors, and upregulate defensive genes in response to enhance resistance~\cite{Baldwin2006}. Herbivorous pests, like \textit{Aphis gossypii} (cotton aphid), are repelled by high concentrations of \ac{HIPV}, altering their feeding behavior. Antagonist insects, including \textit{Trichogramma} wasps, sense \acp{HIPV} to locate herbivore prey, aiding pest control~\cite{Turlings2018}.
    
The \textbf{channel} in agricultural \ac{MC} systems, over which \acp{TX} and \acp{RX} communicate, is typically air or soil. Environmental factors, including wind, temperature, humidity, and soil composition, influence molecule diffusion, advection, and degradation. For instance, wind-driven advection in air channels transports \acp{HIPV} across fields (see Fig.~\ref{fig:Story}), while soil channels rely on slower diffusion.

These components, i.e., \acp{TX}, channels, and \acp{RX}, facilitate diverse forms of communication within agricultural ecosystems. In Table~\ref{tab:MC_Eg}, we summarize several examples of known \ac{MC} mechanisms in such environments.

\section{\ac{HIPV}-Based \ac{MC}}
\label{sec:hipvMC}
In this section, we describe the envisioned \ac{MC} system and the role of \acp{HIPV} in farming environments. Then, we present the experimental design of the proposed microsphere-based \acp{TX} and a characterization of the embedded \ac{HIPV}, i.e., \ac{MeSA}, and their release profile.

\begin{figure}[t]
    \centering
    \includegraphics[width=0.9\linewidth]{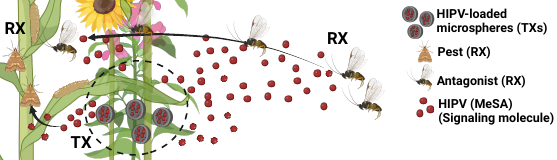}
    \caption{\small Detailed schematic of the proposed \ac{HIPV}-based \ac{MC} system. \Ac{HIPV}-loaded microspheres (\acp{TX}) release their cargo into the environment to repel pests and to attract antagonists (\acp{RX}) (Created with BioRender.com).}
    \label{fig:story_reduced}
\end{figure}

\subsection{\Acp{HIPV}}
In this paper, we focus on the scenario shown in Figs.~\ref{fig:Story} and \ref{fig:story_reduced}, where \ac{HIPV}-loaded microspheres, placed on plant leaves, serve as \acp{TX} to attract antagonists in the environment. The matrix-based microspheres are composed of biodegradable hydrogenated sunflower oil and encapsulate \ac{MeSA}, enabling the release of \ac{MeSA} by diffusion and degradation. The \acp{HIPV} act as signaling molecules that influence the behavior of different \acp{RX} in the environment, as detailed below.

As shown in Fig.~\ref{fig:story_reduced}, the primary \acp{RX} of the released molecules are (i)  \textbf{herbivorous pests}, i.e., aphids, caterpillars, or beetles, which are repelled by \ac{MeSA}, reducing their feeding activity on crops~\cite{chromatography}, or (ii) \textbf{parasitic wasps}, i.e., parasitoids such as \textit{Trichogramma species}, \textit{Braconid wasps}, and members of the Trichogrammatidae and Braconidae families, which are attracted to \ac{MeSA}, thereby enhancing biological pest control by targeting pest eggs or larvae~\cite{Fontana2011}.

\subsection{Experimental \ac{TX} Design}
\begin{figure}[t]
    \centering
    \includegraphics[width=1\linewidth]{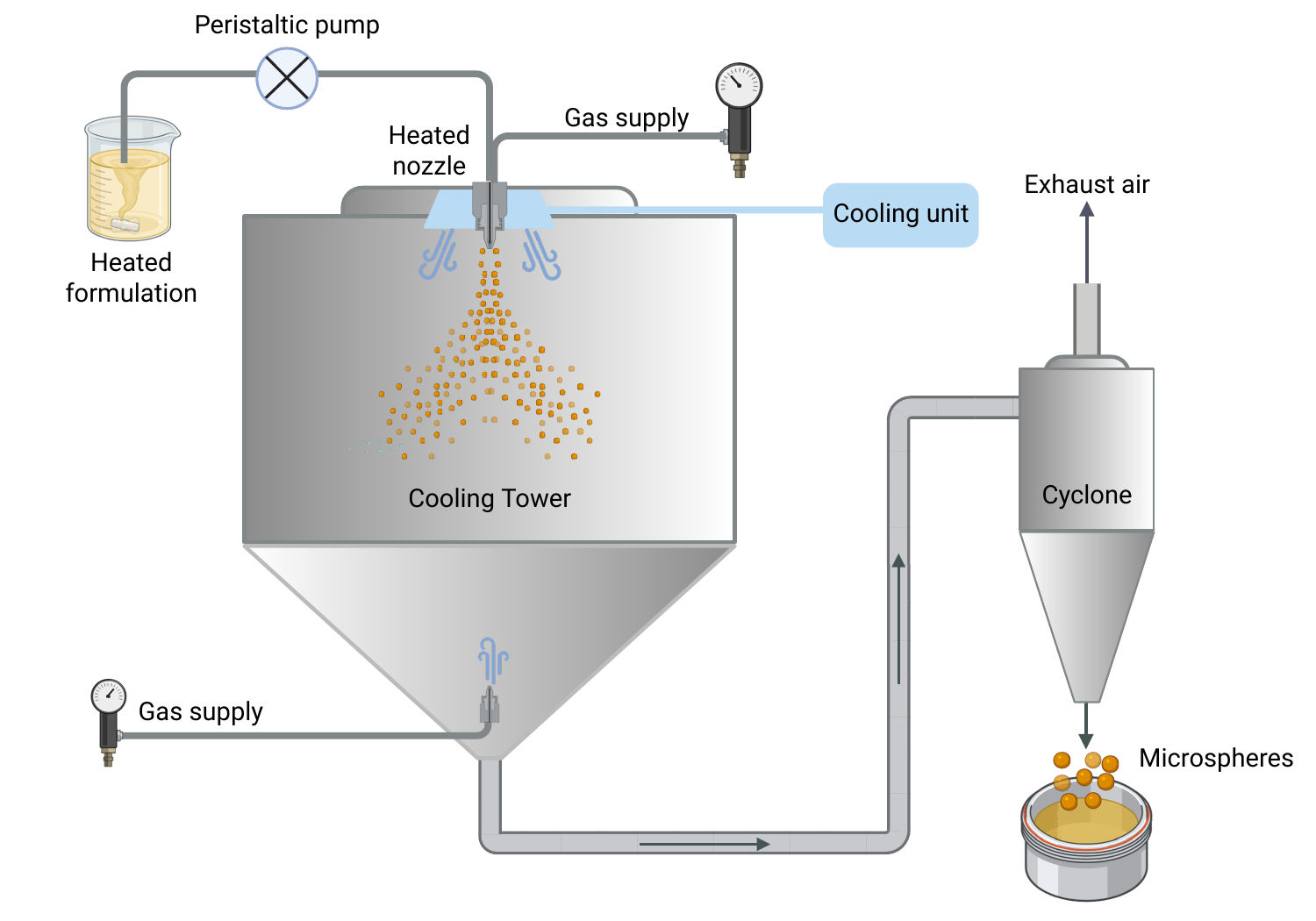}
    \caption{Schematic representation of the spray congealing apparatus used for producing lipid matrix microspheres (Created with BioRender.com).}
    \label{fig:schematic_SCP}
\end{figure}
Matrix-based microspheres containing \ac{MeSA}, acting as \acp{TX}, were produced using a spray congealing process, schematically illustrated in Fig.~\ref{fig:schematic_SCP}. The matrix material, hydrogenated sunflower oil with a melting point of \SI{70}{\degreeCelsius}, was first melted at a controlled temperature. The spray tower was precooled by applying a flow of cool air for \SI{10}{\minute} to reach a temperature of at least \SI{15}{\degreeCelsius}. The molten matrix was maintained at \SI{76}{\degreeCelsius} using a water bath and continuously mixed. \Ac{MeSA} was then homogeneously incorporated into the molten matrix material. The formulation was pumped at a rate of \SI{7.1}{\gram\per\second} using a peristaltic pump (Drifton A/S, DNK) into a preheated two-fluid nozzle placed on top of the spray congealing apparatus (DIVA Sprühtechnik GmbH, GER). The resulting formulation was atomized into a cooled spray tower using compressed air at \SI{2}{\bar}, where the generated droplets rapidly solidified into microspheres. An additional countercurrent airflow of \SI{5}{\bar} was applied at the bottom of the spray tower. The resulting microspheres were separated from the air stream using a cyclone and collected at the end of the process. Particle size analysis was conducted using a Mastersizer $3000$ (Malvern Panalytical, UK) equipped with a dry powder dispersion unit (Aero S). The particle size distribution was measured as $\mathrm{Dv}(50) = \SI{180}{\micro\meter}$, where $\mathrm{Dv}(50)$ indicates that \SI{50}{\percent} of the particles (by volume) have a diameter below \SI{180}{\micro\meter}. The physical and chemical properties of the used \ac{MeSA} molecules are summarized in Table~\ref{tab:MeSA_properties}. Each produced microsphere contains a \SI{10}{\percent} load of \ac{MeSA} molecules by mass.
\begin{table}[ht]
\centering
\caption{Physical and chemical properties of \ac{MeSA}.}
\label{tab:MeSA_properties}
\begin{tabular}{|lc|}
\hline
Molar Mass & \SI{152.149}{\gram\per\mol} \\
Density & \SI{1.174}{\gram\per\cubic\centi\meter} \\
Melting Point & \SI{-8.6}{\degreeCelsius} \\
Boiling Point & \SI{222}{\degreeCelsius} \\
Vapor Pressure & \SI{13}{\pascal} at \SI{20}{\degreeCelsius} \\
\hline
\end{tabular}
\end{table}

\subsection{\Ac{MeSA} Release Kinetics}\label{sec:KPmodel}
\begin{figure}[t]
    \centering
    \includegraphics[width=1\linewidth]{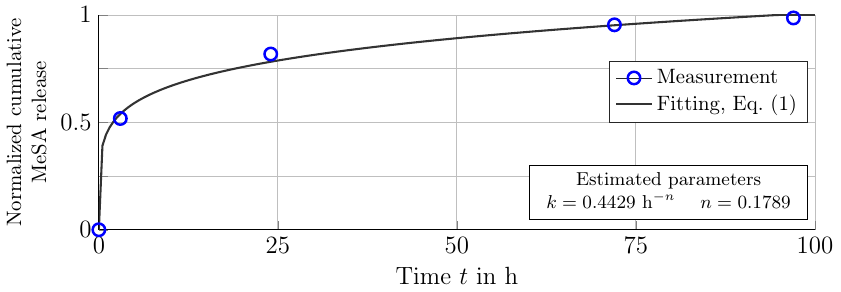}
    \caption{Normalized cumulative release of \ac{MeSA} from microspheres over time, showing experimental data and the fitted Korsmeyer-Peppas model with $k = \SI{0.4429}{\hour\tothe{-n}}$ and $n = 0.1789$.}
    \label{fig:release_curve}
\end{figure}

To incorporate the proposed microsphere-based \acp{TX} into the channel model in Section~\ref{sec:system}, we investigate their \ac{MeSA} release kinetics in the following. To measure the release kinetics experimentally, the microspheres were exposed to air at room temperature. Samples were prepared every few hours by adding \SI{0.05}{\gram} of \ac{MeSA} microspheres and \SI{1}{\micro\liter} of an \ac{IS} to vials. The amount of residual \ac{MeSA} in the samples was detected using \ac{HS-SPME} and \ac{IS} calibration. \acused{SPME}Therefore, an \ac{SPME} fiber was exposed to the samples, allowing the \ac{MeSA} and the \ac{IS} to partition between the fiber and the sample until an equilibrium was reached. Then, the \ac{SPME} fiber was analyzed using gas chromatography with flame ionization detection. By calculating the residual \ac{MeSA} concentration in the microspheres at different times, the normalized cumulative release kinetics of \ac{MeSA} over time were obtained (see Fig.~\ref{fig:release_curve}). 

To analyze the measured release kinetics, we fitted the experimental data to the Korsmeyer-Peppas model~\cite{KORSMEYER1981211}, a semi-empirical model that is commonly used to describe the release of molecules from polymeric matrix systems. The model describes the cumulative amount of released molecules $M(t)$ as follows
\begin{align}\label{eq:peppas}
    \frac{M(t)}{M_\infty} = k t^n\,,
\end{align}
where $M_\infty$ is the total amount of molecules released at infinite time (equivalent to the initial loading if everything is released), $k$ is the release rate constant, and $n$ is the release exponent indicative of the release mechanism~\cite{KORSMEYER1981211}. Figure~\ref{fig:release_curve} shows the measured release kinetics (blue markers), the results from fitting \eqref{eq:peppas} to the measurement data (black curve), and the model parameters $k$ and $n$ estimated during the fitting process. From the figure it can be observed that the experimentally measured release kinetics of the considered microsphere-based \ac{TX} are well\footnote{The fitting quality is quantified by the coefficient of determination ($R^2 = 0.9969$)~\cite{SeberWild2005}. The \SI{95}{\percent} confidence intervals are $k \in [0.3647, 0.5273]$ and $n \in [0.1343, 0.2273]$.} approximated using \eqref{eq:peppas}. 
%
\section{Channel Model}
\label{sec:system}
In this section, we derive the governing equation describing how \ac{MeSA} released by the microsphere-based \acp{TX} propagates through the turbulent atmosphere. Starting from mass conservation and Fick's law, we obtain the advection-diffusion equation for the instantaneous concentration field; however, its direct solution under turbulent flow is computationally prohibitive. We therefore separate the field into mean and fluctuating components, which introduces an unknown turbulent flux term. This yields the Reynolds-averaged advection-diffusion equation with eddy diffusion coefficients that governs \ac{MeSA} transport through the turbulent atmosphere.

\subsection{Mass Conservation and Fick's Law}
From the principle of \emph{conservation of mass}, a fundamental law of physics stating that mass cannot be created or destroyed, applied to a fixed control volume together with the divergence theorem~\cite{ChorinMarsden1990,Kellogg1967}, the pointwise species conservation equation at location $\mathbf{x}$ and time $t$ follows as~\cite{BirdTransport}
\begin{equation}
\frac{\partial c(\mathbf{x},t)}{\partial t} + \nabla \cdot (c(\mathbf{x},t)\cdot \mathbf{u}(\mathbf{x},t))
= -\nabla \cdot \mathbf{j}(\mathbf{x},t) + S(\mathbf{x},t),
\label{eq:species_conservation_general}
\end{equation}
where $c$ is the mass concentration, $\mathbf{u}$ is the velocity field, $\mathbf{j}$ is the non-advective flux vector, $S$ represents internal sources, and $\nabla = \left(\frac{\partial}{\partial x}, \frac{\partial}{\partial y}, \frac{\partial}{\partial z}\right)$ and $\nabla \cdot$ denote the gradient and divergence operators, respectively.

The non-advective flux $\mathbf{j}$ must be specified through a constitutive relation. For molecular-scale transport, $\mathbf{j}$ represents the \textit{diffusive flux} and is governed by Fick's law of diffusion, which states that the diffusive mass flux is proportional to the negative concentration gradient
\begin{equation}
\mathbf{j}(\mathbf{x},t) = -D_{\mathrm{m}} \nabla c(\mathbf{x},t),
\label{eq:fick_law}
\end{equation}
where $D_{\mathrm{m}}$ is the molecular diffusion coefficient. Substituting~\eqref{eq:fick_law} into~\eqref{eq:species_conservation_general} yields
\begin{equation}
\frac{\partial c(\mathbf{x},t)}{\partial t} + \nabla \cdot (c(\mathbf{x},t)\cdot \mathbf{u}(\mathbf{x},t))
= D_{\mathrm{m}} \nabla^2 c(\mathbf{x},t) + S(\mathbf{x},t),
\label{eq:advection_diffusion_molecular}
\end{equation}
where $\nabla^2$ denotes the Laplacian operator.

\subsection{Turbulent Flow: Reynolds Decomposition}
Under realistic atmospheric boundary-layer conditions, specifically within the surface layer (the lowest 50 m above ground, where surface friction and thermal effects are the primary drivers of turbulence), the velocity and concentration fields are inherently turbulent, exhibiting fluctuations across a wide range of spatial and temporal scales~\cite{Stull1988}. Agricultural fields and crop canopies are entirely subject to this regime. The surface layer is characterized by rapid, chaotic velocity and concentration fluctuations on timescales from seconds to minutes, generated by wind shear over vegetation and soil heating.

Direct numerical simulation of~\eqref{eq:advection_diffusion_molecular} using the instantaneous turbulent velocity field $\mathbf{u}(\mathbf{x},t)$ within the surface layer would require resolving all turbulent fluctuations explicitly, which is computationally prohibitive. To obtain tractable equations, we decompose the instantaneous fields in~\eqref{eq:advection_diffusion_molecular} into a time-averaged component and turbulent fluctuations using Reynolds decomposition~\cite{StephenBPope_2001}
\begin{equation}
c(\mathbf{x},t) = \overline{c}(\mathbf{x},t) + c'(\mathbf{x},t),
\label{eq:reynolds_rho}
\end{equation}
\begin{equation}
\mathbf{u}(\mathbf{x},t) = \overline{\mathbf{u}}(\mathbf{x},t) + \mathbf{u}'(\mathbf{x},t),
\label{eq:reynolds_u}
\end{equation}
where the overbar denotes the time average (defined in Appendix~\ref{sec:Apnx_mean0}) and the prime denotes the turbulent fluctuation.
By definition, the time average of the fluctuation is zero: $\overline{c'}(\mathbf{x},t)  = 0$ and $\overline{\mathbf{u}'}(\mathbf{x},t)  = \mathbf{0}$ (see Appendix~\ref{sec:Apnx_mean0}). As shown below, once an appropriate closure model is applied, the fluctuating components $c'$ and $\mathbf{u}'$ no longer appear explicitly in the governing equation; in the remainder of this paper, we therefore consider exclusively the mean fields $\overline{c}$ and $\overline{\mathbf{u}}$. Their effect on the governing equation is nonetheless retained through the turbulent flux term noted above, which the closure model expresses in terms of the mean fields.

Substituting~\eqref{eq:reynolds_rho} and \eqref{eq:reynolds_u} into~\eqref{eq:advection_diffusion_molecular}, and applying time-averaging leads to a Reynolds-averaged transport equation
\begin{align}\label{eq:reynolds_averaged}
\begin{split}
\frac{\partial \overline{c}(\mathbf{x},t)}{\partial t} &+ \overline{\mathbf{u}}(\mathbf{x},t) \cdot \nabla \overline{c}(\mathbf{x},t) =
\\& -\nabla \cdot \overline{\mathbf{u}' c'}(\mathbf{x},t) + D_{\mathrm{m}} \nabla^2 \overline{c}(\mathbf{x},t) + \overline{S}(\mathbf{x},t),
\end{split}
\end{align}
where the term $\overline{\mathbf{u}' c'}(\mathbf{x},t)$ represents the turbulent flux vector, i.e., the transport of mass by turbulent velocity fluctuations correlated with concentration fluctuations. This term constitutes a \emph{closure problem}: a generic feature of turbulence modeling whereby averaging introduces more unknowns than available equations~\cite{StephenBPope_2001}. Here, the new unknown is the turbulent flux $\overline{\mathbf{u}'c'}(\mathbf{x},t)$, and closing the system requires an additional modeling assumption, such as the K-theory closure introduced below.

The closure problem arises from averaging the nonlinear advection term in~\eqref{eq:advection_diffusion_molecular}. When the instantaneous fields
$c(\mathbf{x},t)$ and $\mathbf{u}(\mathbf{x},t)$ are decomposed via Reynolds decomposition and the resulting equation is time-averaged, the product of fluctuations $\overline{\mathbf{u}' c'}$ emerges as an unknown. This correlation cannot be expressed in terms of the mean fields $\overline{c}$ and $\overline{\mathbf{u}}$, as it depends on the statistics of the fluctuations, not just on the mean values.

To this end, we require a \emph{closure model}: a physically motivated assumption that expresses $\overline{\mathbf{u}' c'}$ in terms of known quantities such as the mean fields and their gradients~\cite{StephenBPope_2001}.
The employed closure model is motivated by physical reasoning (the assumption that turbulent transport acts like molecular diffusion), dimensional analysis (the flux must scale with a gradient and a diffusion coefficient), or empirical observations from laboratory and field experiments. Thus, the closure model is based on an assumption leveraging physical intuition, not a fundamental derivation.

\subsection{Closure K-Theory}
To close~\eqref{eq:reynolds_averaged}, we invoke \emph{K-theory}\footnote{Also refered to as the gradient-transport hypothesis or eddy-diffusivity theory~\cite{StephenBPope_2001}.}, which assumes that turbulent fluxes are proportional to mean gradients, analogous to molecular diffusion
\begin{equation}
\overline{\mathbf{u}' c'}(\mathbf{x},t) \approx -\mathbf{K}(\mathbf{x},t) \nabla \overline{c}(\mathbf{x},t) ,
\label{eq:k_theory}
\end{equation}
where $\mathbf{K}(\mathbf{x},t)$ is the eddy diffusion tensor, and $\mathbf{K}(\mathbf{x},t)\nabla \overline{c}(\mathbf{x},t)$ denotes the corresponding matrix-vector product, which characterizes the effective diffusion coefficient induced by turbulent mixing. In general, $\mathbf{K}(\mathbf{x},t)$ is taken to be a diagonal tensor, $\mathbf{K}(\mathbf{x},t) = \mathrm{diag}(K_x(\mathbf{x},t), K_y(\mathbf{x},t), K_z(\mathbf{x},t))$, where $\mathrm{diag}(\cdot)$ denotes the diagonal operator, which maps a tuple of scalars to the matrix having those scalars on its main diagonal and zero off-diagonal entries. Here, $K_x, K_y, K_z$ are the eddy diffusion coefficients along each coordinate direction, and the specific assumptions adopted for these components in the considered scenario are given in Section~\ref{sec:AssJust}. In contrast to the molecular diffusion coefficient $D_{\mathrm{m}}$, which only depends on the viscosity of the fluid, the size of the particles, and temperature, eddy diffusion coefficients depend on the turbulence characteristics and vary with position and atmospheric stability~\cite{Monin1954}.
For atmospheric boundary-layer conditions, the eddy diffusion coefficients can be derived from the Monin-Obukhov similarity theory~\cite{Monin1954} and computed using turbulence parameterizations 
based on surface fluxes and local atmospheric stratification~\cite{Stull1988}.

Substituting~\eqref{eq:k_theory} into~\eqref{eq:reynolds_averaged} yields a Reynolds-averaged advection-diffusion equation with eddy diffusion coefficients
\begin{align}
\begin{split}
\frac{\partial \overline{c}(\mathbf{x},t)}{\partial t} + \overline{\mathbf{u}}(\mathbf{x},t) \cdot \nabla \overline{c}(\mathbf{x},t)
&= \nabla \cdot \left[\mathbf{K}(\mathbf{x},t) \nabla \overline{c}(\mathbf{x},t)\right] \\&+ D_{\mathrm{m}} \nabla^2 \overline{c}(\mathbf{x},t) + \overline{S}(\mathbf{x},t) .
\label{eq:reynolds_averaged_closed}
\end{split}
\end{align}
With this closure, the fluctuating components $c'$ and $\mathbf{u}'$ no longer appear explicitly in~\eqref{eq:reynolds_averaged_closed}; their net effect on the mean concentration field is instead fully captured by the eddy diffusion tensor $\mathbf{K}(\mathbf{x},t)$. Consequently,~\eqref{eq:reynolds_averaged_closed} involves exclusively the mean concentration and velocity fields, $\overline{c}(\mathbf{x},t)$ and $\overline{\mathbf{u}}(\mathbf{x},t)$.

In atmospheric applications, molecular diffusion (see Appendix~\ref{ap:diffusion}) is negligible compared to eddy
diffusion\footnote{In this study, $D_{\mathrm{m}} \approx \SI{1.0e-5}{\square\meter\per\second}$ (see Appendix~\ref{ap:diffusion}), while the eddy diffusion coefficients range from about \SI{0.01}{\square\meter\per\second} to \SI{3}{\square\meter\per\second} (see Appendix~\ref{ap:meteorology} and Section~\ref{sec:simulation}).} (i.e., $D_{\mathrm{m}} \ll K_x, K_y, K_z$). Thus, the molecular diffusion term in~\eqref{eq:reynolds_averaged_closed} can be neglected, yielding
\begin{align}
\begin{split}
\frac{\partial \overline{c}(\mathbf{x},t)}{\partial t} +& \overline{\mathbf{u}}(\mathbf{x},t) \cdot \nabla \overline{c}(\mathbf{x},t)
\\&= \nabla \cdot \left[\mathbf{K}(\mathbf{x},t) \nabla \overline{c}(\mathbf{x},t)\right] + \overline{S}(\mathbf{x},t).
\end{split}
\label{eq:governing_equation}
\end{align}
For notational simplicity, we henceforth drop the overbar and write $c(\mathbf{x},t) = \overline{c}(\mathbf{x},t)$, $\mathbf{u}(\mathbf{x},t) = \overline{\mathbf{u}}(\mathbf{x},t)$,
and $S(\mathbf{x},t) = \overline{S}(\mathbf{x},t)$.
\section{Analytical Channel Response}\label{sec:Analytical}
In the following, we derive the analytical solution of \ac{PDE}~\eqref{eq:governing_equation} and introduce a metric to quantify its coverage effectiveness. We first discuss and justify assumptions needed for the derivation based on the physical characteristics of the atmospheric boundary layer and the considered agricultural field, then perform the analytical derivation, and finally define the \ac{CEI} coverage metric.
\subsection{Assumptions and Physical Justification}\label{sec:AssJust}
To obtain a tractable analytical solution for~\eqref{eq:governing_equation} while preserving the dominant physical mechanisms, we introduce the following assumptions
\subsubsection{Spatially Uniform and Time-Varying Velocity Field}

We assume the horizontal wind components vary only in time, not in space and the vertical wind component is zero, i.e.,
\begin{equation}
\mathbf{u}(\mathbf{x}, t) = \mathbf{u}(t) = \big(u_x(t), u_y(t), 0\big).
\label{eq:uniform_velocity}
\end{equation}
This assumption is valid for the following reasons

(i) \textbf{Horizontal uniformity over homogeneous terrain}:
Meteorological data are measured at a reference height $z_{\mathrm{ref}} = \SI{10}{\meter}$~\cite[Table 5.1]{wmo2024guide}. However, in the considered system, microspheres are deployed on the leaves (approximately at $z_s = \SI{1}{\meter}$), where wind speed is reduced by surface friction. In the atmospheric surface layer, the mean wind speed increases logarithmically with height~\cite{Stull1988}. We exploit this to convert the reference wind speed $\mathbf{u}_{10}(t)$, defined as the horizontal wind velocity measured at an elevation of \SI{10}{\meter} above the surface in undisturbed open terrain, to the source height using the logarithmic wind profile
\begin{equation}
\mathbf{u}(t) = \mathbf{u}_{10}(t) \frac{\ln(z_s/z_0)}{\ln(z_{\mathrm{ref}}/z_s)},
\label{eq:log_profile}
\end{equation}
where $z_0 = \SI{0.05}{\meter}$ is the aerodynamic roughness length for a typical agricultural crop canopy~\cite{Stull1988}.

Over a uniform, obstacle-free crop field, the wind field is horizontally homogeneous at any given time instant. Horizontal wind variations arise only from surface roughness heterogeneity (trees, buildings, topography), which is absent in a uniform cultivated field. Therefore, the horizontal wind components depend on time and height, but not on the horizontal position $(x, y)$. 

(ii) \textbf{Mean vertical wind:} The assumption $u_z = 0$ in~\eqref{eq:uniform_velocity} is justified because 
over a homogeneous, flat agricultural field with no sources or sinks of air, the mean vertical velocity must 
vanish by symmetry. There is no physical reason for systematic upward or downward motion 
of air on average. In reality, turbulent convection creates chaotic vertical fluctuations $u_z'$ (updrafts and downdrafts on small scales). However, when time-averaged over the timescale of interest (minutes to hours), these fluctuations cancel, leaving $u_z \approx 0$~\cite{Stull1988}. The effect of these turbulent vertical fluctuations on concentration is captured implicitly through the eddy diffusion coefficient in the $z$ direction, $K_z(t)$.

(iii) \textbf{Small domain size:} Horizontal wind gradients in the atmosphere occur over large scales (kilometers to tens of kilometers), driven by pressure gradients and atmospheric circulation patterns. A typical field size is much smaller than these scales. Therefore, the wind is spatially uniform at any given time instant. However, the wind does change between different times (hours, days) due to diurnal heating cycles and weather patterns~\cite{Stull1988}.

\subsubsection{Anisotropic, Time-Varying, and Spatially Uniform Diffusion}
We assume turbulent diffusion is anisotropic and time-dependent, but spatially uniform, i.e.,
\begin{equation}
\mathbf{K}(\mathbf{x}, t) = \mathbf{K}(t) = \text{diag}\big(K_x(t), K_y(t), K_z(t)\big).
\label{eq:diagonal_diffusion}
\end{equation}
This assumption is valid for the following reasons

(i) \textbf{Anisotropy:} Atmospheric turbulence has different intensity in the vertical and horizontal directions. When a small volume of air is displaced vertically, it experiences a restoring force that opposes the displacement. In stable conditions this force pushes it back downward, while in unstable conditions it amplifies the upward motion~\cite{Gifford1961}. Horizontal displacements, by contrast, experience no restoring force, since temperature varies only with height, not in horizontal direction. Consequently, horizontal turbulent kinetic energy is always larger than vertical turbulent kinetic energy, i.e., $K_x(t), K_y(t) > K_z(t)$~\cite{Stull1988}. In reality within the horizontal plane, turbulence intensity differs between the along-wind and cross-wind directions~\cite{Hanna1982}. This anisotropy is set by the wind direction and therefore rotates as the wind direction changes over time. The spatial Cartesian coordinates $x,y$, by contrast, are fixed to the deployment field and do not rotate with the wind. Expressing the wind-aligned anisotropy in this fixed frame would therefore generally require a diffusion tensor with nonzero off-diagonal terms, rather than the diagonal tensor assumed in~\eqref{eq:diagonal_diffusion}. We instead distribute the horizontal turbulent diffusion equally onto the two fixed axes, i.e., $K_x(t) = K_y(t)$, which amounts to averaging the along-wind/cross-wind anisotropy over all wind directions.

(ii) \textbf{Time dependence:} The magnitude of all components in $\mathbf{K}(t)$ varies over the diurnal cycle, driven by solar heating and radiative cooling. Daytime solar heating drives strong convection, producing large turbulent kinetic energy and a large diffusion coefficient. In contrast, nighttime radiative cooling suppresses turbulence, producing small diffusion coefficients~\cite{Stull1988}.

(iii) \textbf{Spatial uniformity:} Over a homogeneous crop field with uniform terrain and no obstacles, the surface characteristics (e.g., roughness and thermal properties) are uniform everywhere. Since the eddy diffusion coefficients depend on the surface properties, stability, and local turbulent kinetic energy, and these are uniform over the considered domain at any given time, $\mathbf{K}$ is spatially uniform. 
\subsubsection{Point Source with Korsmeyer-Peppas Emission}
The source is localized at position $\mathbf{x}_s = (x_s, y_s, z_s)$ and emits according to the Korsmeyer-Peppas model as shown in~\eqref{eq:peppas}, thus the \ac{MeSA} release rate from one microsphere can be characterized as
\begin{equation}
S(\mathbf{x}, t) = M_\infty k n \, t^{n-1} \, \delta^3(\mathbf{x} - \mathbf{x}_s),
\label{eq:source_term_final}
\end{equation}
where $\delta^3(\mathbf{x} - \mathbf{x}_s)$ is the \ac{3D} Dirac delta function, which localizes the source at position $\mathbf{x}_s$. As the number of deployed microspheres is typically extremely high ($\approx 3.531\times10^{10}$, see Appendix~\ref{ap:N_HIPVs}), we approximate the release using only $100$ point sources, among which the considered number of microspheres is assumed to be distributed equally. This approximation is reasonable because the microspheres within each deployment region are clustered much more closely together than the size of the considered field (Section~\ref{sec:simulation}). At this scale, the microspheres within a cluster experience essentially the same wind and eddy diffusion, so replacing them with a single point source releasing their combined mass has a negligible effect on the resulting \ac{MeSA} concentration field, while keeping the evaluation of~\eqref{eq:cir_delayed_release} also computationally tractable.
\subsubsection{Boundary and Initial Conditions}\label{sec:GroundBC}
The semi-infinite domain $z \geq 0$ represents the atmosphere above ground level.
\paragraph{Initial Condition (Clean Atmosphere)}
We assume that the atmosphere is initially free of \ac{MeSA} and  the release starts at time $t = 0^+$, i.e.,
\begin{equation}
c(\mathbf{x}, 0^+) = 0
\label{eq:ic_clean}
\end{equation}
\paragraph{Ground-Level Boundary Conditions}

We consider two physically distinct scenarios at $z = 0$

(i) \textbf{Absorbing Boundary:}
\begin{equation}
c(x, y, 0, t) = 0 \quad \text{for } t > 0 .
\label{eq:bc_ground_absorbing}
\end{equation}
This Dirichlet boundary condition assumes the ground surface is a perfect sink for propagating particles. Physical uptake mechanisms include foliar absorption by vegetation, soil sorption, and microbial degradation. Consequently, particles are absorbed rapidly upon contact with the ground.

(ii) \textbf{Reflective Boundary:}
\begin{equation}
\frac{\partial c}{\partial z}\bigg|_{z=0} = 0 \quad \text{for } t>0.
\label{eq:bc_ground_reflective}
\end{equation}
This Neumann boundary condition assumes the ground surface is impermeable and does not absorb any particles. Particles reaching the ground are reflected upward and continue diffusing in air. This is appropriate for non-porous surfaces or when surface deposition is negligible compared to atmospheric transport.

\paragraph{Spatial Unboundedness}
\begin{equation}
c(x, y, z, t) \to 0 \quad \text{as } |x| \to \infty, \; |y| \to \infty, \; \text{and} \; z \to \infty .
\label{eq:bc_infinity}
\end{equation}
The domain is semi-infinite. It is horizontally unbounded in all directions (no boundaries 
at $x = \pm \infty$ and $y = \pm \infty$), and unbounded above ($z \to \infty$). 
Concentration decays to zero as we move far from the source in any horizontal direction 
or in positive $z$-direction.

\subsection{Analytical Solution}
Exploiting the assumptions regarding the wind velocity $\mathbf{u}(t)$ in~\eqref{eq:uniform_velocity}, eddy diffusion tensor $\mathbf{K}(t)$ in~\eqref{eq:diagonal_diffusion}, and the source term in~\eqref{eq:source_term_final}, \eqref{eq:governing_equation} can be simplified yielding the following \ac{PDE}

\begin{align}
\begin{split}
\frac{\partial c(\mathbf{x},t)}{\partial t} +& \mathbf{u}(t) \cdot \nabla c(\mathbf{x},t) \\
&= \nabla \cdot \left[\mathbf{K}(t) \nabla c(\mathbf{x},t)\right] + M_\infty k n \, t^{n-1} \, \delta^3(\mathbf{x} - \mathbf{x}_s).
\end{split}
\label{eq:pde_statement}
\end{align}
The proposed solution strategy comprises two stages: we first derive the \ac{CIR} for an instantaneous point release in terms of a Green's function (Lemma~\ref{lem:impulse}), and then extend it to the continuous release from the considered sources. Subsequently, the ground boundary conditions are incorporated via the method of images (Lemma~\ref{lem:bc}), and the volume-integrated concentration used throughout the paper is derived in closed form (Lemma~\ref{lem:volintegral}).

\subsubsection{Impulse Response for an Instantaneous Point Source}
Considering an impulse released at time $\tau$ from location $\mathbf{x}_s$, \eqref{eq:pde_statement} changes to
\begin{align}
\begin{split}
\frac{\partial c(\mathbf{x},t)}{\partial t} +& \mathbf{u}(t) \cdot \nabla c(\mathbf{x},t) \\
&= \nabla \cdot \left[\mathbf{K}(t) \nabla c(\mathbf{x},t)\right] + \delta^3(\mathbf{x} - \mathbf{x}_s) \, \delta(t-\tau).
\end{split}
\label{eq:pde_impulse_detail}
\end{align}

\begin{lemma}[Point-Source Impulse Response]\label{lem:impulse}
The solution to~\eqref{eq:pde_impulse_detail} for $t \geq \tau$ is an anisotropic Gaussian given as follows
\begin{align}
\begin{split}
G(\mathbf{x}, t; \tau; \mathbf{x}_s) =&\ \frac{1}{(2\pi)^{3/2}\sqrt{\det \boldsymbol{\Sigma}(t;\tau)}} \\
&\times \exp\!\left[-\tfrac{1}{2}\, \mathbf{d}^{\!\top}(t;\tau) \boldsymbol{\Sigma}^{-1}(t;\tau) \, \mathbf{d}(t;\tau)\right],
\end{split}
\label{eq:cir_delayed_release}
\end{align}
where $\mathbf{d}(t;\tau) \equiv \mathbf{x} - \mathbf{x}_s - \boldsymbol{\mu}(t;\tau)$ is the position relative to the mean advective displacement,
$
\boldsymbol{\mu}(t;\tau) = \int_\tau^t \mathbf{u}(\eta) \, \mathrm{d}\eta$,  $\boldsymbol{\Sigma}(t;\tau) = \mathrm{diag}\big(\sigma_x^2(t;\tau), \sigma_y^2(t;\tau), \sigma_z^2(t;\tau)\big)
$, and $\sigma_i^2(t;\tau) = 2\int_\tau^t K_i(\eta)\,\mathrm{d}\eta$, $i \in \{x,y,z\}$.
\end{lemma}
\begin{proof}
See Appendix~\ref{ap:proof_impulse}.
\end{proof}

\subsubsection{Extension to Time-Dependent Sources}
For a source located at $\mathbf{x}_s$ that emits continuously with time-dependent rate $Q(t)$, i.e., with source term $S(\mathbf{x},t) = Q(t)\,\delta^3(\mathbf{x}-\mathbf{x}_s)$ consistent with the Korsmeyer-Peppas source in~\eqref{eq:source_term_final}, for which $Q(t) = M_\infty k n\,t^{n-1}$, the principle of linear superposition applies: each infinitesimal mass emission $Q(\tau)\,\mathrm{d}\tau$ released at time $\tau$ subsequently evolves according to its own impulse response, from release time $\tau$ to observation time $t$. Integrating the contributions of all past emissions $\tau \in [0,t]$ leads to
\begin{equation}
c(\mathbf{x}, t) = \int_0^t Q(\tau) \, G(\mathbf{x}, t; \tau; \mathbf{x}_s) \, \mathrm{d}\tau.
\label{eq:temporal_convolution_detail}
\end{equation}

\subsubsection{Ground Boundary Conditions}
The method of images enforces the boundary conditions at the ground ($z=0$) by superimposing the source at $\mathbf{x}_s = (x_s, y_s, z_s)$ with an image source at $\mathbf{x}_s^{(\mathrm{i})} = (x_s, y_s, -z_s)$~\cite{Vakilipoor2024}; the sign of the image source is determined by the boundary condition.

\begin{lemma}[Boundary-Adjusted Impulse Response]\label{lem:bc}
For $\beta \in \{-1, +1\}$, the impulse response satisfying the absorbing ($\beta=-1$) or reflective ($\beta=+1$) ground boundary condition is given as follows:
\begin{equation}
G_\beta(\mathbf{x}, t; \tau; \mathbf{x}_s) = G(\mathbf{x}, t; \tau; \mathbf{x}_s) + \beta \, G\big(\mathbf{x}, t; \tau; \mathbf{x}_s^{(\mathrm{i})}\big),
\label{eq:cir_boundary_detail}
\end{equation}
where $G$ is given by~\eqref{eq:cir_delayed_release}. In the following, we use the notation $G_{\mathrm{abs}} := G_{-1}$ and $G_{\mathrm{ref}} := G_{+1}$.
\end{lemma}
\begin{proof}
See Appendix~\ref{ap:proof_bc}.
\end{proof}

\subsubsection{Volume-Integrated Concentration}
In most applications, we are interested in the concentration in a receiver volume rather than the pointwise concentration, i.e., the total mass (or molar amount) $M_\Psi(t) = \iiint_\Psi c(\mathbf{x}, t) \, \mathrm{d}\mathbf{x}$ contained within a finite observation region $\Psi$. For an impulse released at time $\tau$ and ground boundary condition $\beta \in \{-1,+1\}$, the corresponding volume-integrated impulse response is given by
\begin{equation}
H_\Psi^{(\beta)}(t; \tau; \mathbf{x}_s) = \iiint_\Psi G_\beta(\mathbf{x}, t; \tau; \mathbf{x}_s) \, \mathrm{d}\mathbf{x} ,
\label{eq:h_omega_def}
\end{equation}
representing the volume fraction of unit mass released at time $\tau$ that is contained in $\Psi$ at time $t$. Analogously to~\eqref{eq:temporal_convolution_detail}, the corresponding relation for a continuous source follows as
\begin{equation}
M_\Psi(t) = \int_0^t Q(\tau) \, H_\Psi^{(\beta)}(t; \tau; \mathbf{x}_s) \, \mathrm{d}\tau ,
\label{eq:volume_convolution}
\end{equation}
where $M_\Psi(t)$ is the \ac{MeSA} mass within region $\Psi$ at time $t$.

\begin{lemma}[Volume-Integrated Impulse Response]\label{lem:volintegral}
For a rectangular observation region $\Psi = [x_a, x_b] \times [y_a, y_b] \times [z_a, z_b]$, \eqref{eq:h_omega_def} is obtained as
\begin{align}
\begin{split}
H_\Psi^{(\beta)}(t; \tau; \mathbf{x}_s) =&\ \Phi_x(t;\tau;x_s) \, \Phi_y(t;\tau;y_s) \\
&\times \big[\Phi_z(t;\tau;z_s) + \beta \, \Phi_z(t;\tau;-z_s)\big],
\end{split}
\label{eq:volume_integral_rectangular_detail}
\end{align}
where, for $i \in \{x,y,z\}$ and $h \in \{x_s, y_s, z_s, -z_s\}$, each factor is given by
\begin{align}
\begin{split}
\Phi_i(t;\tau;h) =&\ \frac{1}{2}\bigg[\mathrm{erf}\!\left(\frac{i_b-h-\mu_i(t;\tau)}{\sqrt{2}\sigma_i(t;\tau)}\right) \\
&\ - \mathrm{erf}\!\left(\frac{i_a-h-\mu_i(t;\tau)}{\sqrt{2}\sigma_i(t;\tau)}\right)\bigg].
\end{split}
\label{eq:phi_def}
\end{align}
Here, $\mathrm{erf}(z) = \frac{2}{\sqrt{\pi}} \int_0^z \mathrm{e}^{-u^2} \mathrm{d}u$ denotes the error function.
\end{lemma}
\begin{proof}
See Appendix~\ref{ap:proof_volintegral}.
\end{proof}
\begin{figure*}[t]
    \centering
    \includegraphics[width=\linewidth]{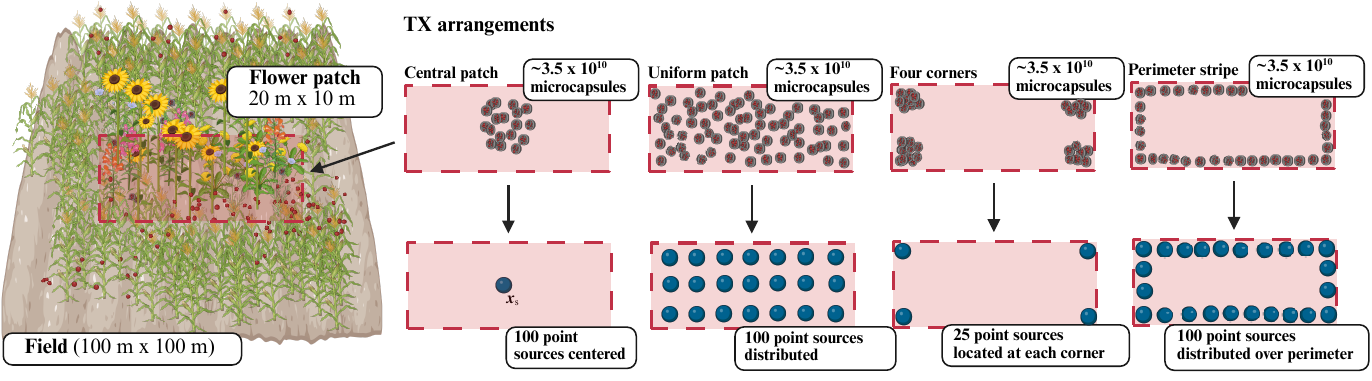}
    \caption{\small Simulation scenario (left) and different TX arrangements and source distributions (Created with BioRender.com).}
    \label{fig:sim_scenario}
\end{figure*}
\subsection{Coverage Effectiveness Index}\label{sec:CEI}
The success of the proposed system depends critically on achieving sufficient \ac{MeSA} concentration throughout the target region for a sufficient duration. Because the \ac{MeSA} concentration field varies continuously over the course of a day, driven by the diurnal evolution of wind and turbulent mixing, an instantaneous coverage value cannot be used to fairly compare different deployment strategies; a single, time-averaged summary value is needed instead. To quantify the achievement of this task, we introduce the \ac{CEI}, a dimensionless metric that measures the effective spatial and temporal coverage of \ac{MeSA} above a biologically relevant concentration threshold.

The \ac{CEI} is defined as the time-averaged fraction of a region $\Psi$ where the \ac{MeSA} concentration exceeds a threshold $C_{\mathrm{th}}$
\begin{equation}
\text{CEI}(t, C_{\mathrm{th}}) = \frac{1}{t} \int_0^t \frac{1}{|\Psi|} \iiint_\Psi
\mathds{1}(c(\mathbf{x}, \tau) \geq C_{\mathrm{th}}) \, \mathrm{d}\mathbf{x} \, \mathrm{d}\tau.
\label{eq:CEI_definition}
\end{equation}
Here, $\mathds{1}(\cdot)$ is the indicator function, and $|\Psi|$ is the volume of the region of interest.
The region $\Psi$ can represent either the entire environment or a sub-region of interest. For example, if antagonistic insects concentrate around specific beehives or protected crops, $\Psi$ would be chosen to encompass those target regions. The threshold $C_{\mathrm{th}}$ is typically set to a biologically relevant value such as the minimum \ac{MeSA} sensing threshold of antagonists or the repellent threshold of herbivorous pests.
%

%
%
The \ac{CEI} in~\eqref{eq:CEI_definition} is a single scalar value $\in [0, 1]$, where $\text{CEI} = 1$ indicates
complete coverage (the concentration exceeds $C_{\mathrm{th}}$ throughout $\Psi$ at all times up to $t$), $\text{CEI} = 0$ indicates
no coverage, and intermediate values indicate partial coverage, i.e., the time-averaged fraction of the volume of $\Psi$ in which the concentration exceeds $C_{\mathrm{th}}$.
\section{Simulation Results}\label{sec:simulation}
In the following, we quantitatively evaluate the scenario introduced in Fig.~\ref{fig:Story}, in which \ac{MeSA} released from microsphere-based \acp{TX} propagates into agricultural fields to attract antagonists. We first describe how the time-varying wind and eddy diffusion coefficients are obtained. Then, we define the simulation domain and the four \acp{TX} arrangements considered. Finally, we analyze the \ac{MeSA} concentration profiles and the resulting \ac{CEI} across different locations, dates, release times, and ground boundary conditions.

\begin{table}[t!]
\caption{Coordinates and area names for the three selected agricultural locations in Germany.}
\centering
\begin{tabular}{|c|c|c|}
\hline
\textbf{Latitude} & \textbf{Longitude} & \textbf{Area Name} \\
\hline
49.987145\textdegree{} & 7.964775\textdegree{} & Geisenheim \\
\hline
49.547497\textdegree{} & 10.947100\textdegree{} & Erlangen \\
\hline
47.867320\textdegree{} & 11.907932\textdegree{} & Bruckm\"uhl \\
\hline
\end{tabular}
\label{tab:location}
\end{table}

\subsection{Wind and Eddy Diffusion Coefficients}\label{sec:windeddy}
The wind velocity $\mathbf{u}(t)$ in~\eqref{eq:uniform_velocity} and the anisotropic eddy diffusion coefficient vectors $\mathbf{K}(t)$ in~\eqref{eq:diagonal_diffusion} are derived from reanalysis meteorological data\footnote{Reanalysis data is historical weather data reconstructed by combining real-world observations with a numerical weather model, giving physically consistent values at any location and time, in contrast to raw station measurements (sparse, with gaps) or forecasts (predictions of the future).}, with $\mathbf{K}(t)$ obtained via \ac{MOST}\footnote{In this work, \ac{MOST} is used to obtain the time-varying eddy diffusion coefficients from meteorological parameters. Technically, it relates near-surface turbulent transport to the surface momentum and heat fluxes through the friction velocity and the Obukhov length; see Appendix~\ref{ap:meteorology} for details.}~\cite{Monin1954}. For each of the three locations in Table~\ref{tab:location} and each of four considered dates (May $1$, June $1$, July $1$, and August $1$, 2025), a two-day time series of wind and eddy diffusion coefficients is retrieved at a temporal resolution of $\Delta t = \SI{60}{\second}$, yielding $12$ distinct meteorological cases. These four dates fall within the core growing season in Germany, from late spring to late summer, when flower patches are typically managed for an extended bloom period~\cite{Suedzucker2021FlowerStrips} and antagonist activity, being temperature-dependent, is at its highest~\cite{Tougeron2020}.
To determine the optimal deployment time for microspheres, simulations are performed for four distinct release times per day ($00\tcolon 00$, $06\tcolon 00$, $12\tcolon 00$, and $18\tcolon 00$ local time), each followed by a \SI{24}{\hour} simulation.
The details of the meteorological data retrieval, the wind time-series construction, and the computation of the eddy diffusion coefficients are provided in Appendix~\ref{ap:meteorology}.

\begin{figure*}[t]
    \centering
    \includegraphics[width=\linewidth]{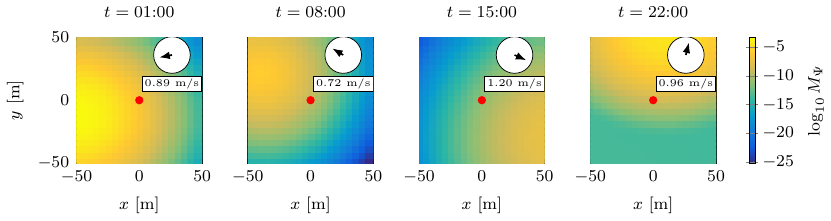}
    \caption{\small Spatial distribution of the volume-integrated \ac{MeSA} mass per cube (log$_{10}$ scale) for the ``central'' \ac{TX} arrangement in Erlangen, May $1$, 2025, the absorbing ground boundary, and release starting at $00\tcolon 00$. The four panels correspond to $t \in \{01\tcolon 00,\, 08\tcolon 00,\, 15\tcolon 00,\, 22\tcolon 00\}$. Each panel shows the mass within the height layer $z \in [1, 2]~\si{\meter}$. The red dots mark the source location, and the instantaneous wind direction and speed at that time are shown in the top right.}
    \label{fig:snapshots}
\end{figure*}

\subsection{Simulation Scenarios}
The considered region $\Psi$, centered on the \ac{TX} deployment region, extends horizontally across a $\SI{100}{\meter} \times \SI{100}{\meter}$ domain, defined by $x \in [-50, 50]~\si{\meter}$ and $y \in [-50, 50]~\si{\meter}$ (see Fig.~\ref{fig:sim_scenario}). Vertically, the domain extends from ground level ($z = 0$) to a height of $z = \SI{10}{\meter}$. This yields a total volume of $|\Psi| = \SI{1e5}{\cubic\meter}$. To compute the \ac{CEI} in~\eqref{eq:CEI_definition}, region $\Psi$ is partitioned into $4000$ rectangular cubes of size $\SI{5}{\meter} \times \SI{5}{\meter} \times \SI{1}{\meter}$ ($20 \times 20 \times 10$ cubes). The \ac{MeSA} mass integrated within each cube is evaluated by~\eqref{eq:volume_convolution}, for both considered ground boundary conditions introduced in Section~\ref{sec:GroundBC}.

We assume deployment of \SI{100}{\kilo\gram} of microspheres distributed equally among $N = 100$ point sources located at height $z_s = \SI{1}{\meter}$. From experiments, the microspheres have a \SI{10}{\percent} \ac{MeSA} loading capacity by mass, which yields a total \ac{MeSA} release of \SI{10}{\kilo\gram}. The total deployment mass of \SI{100}{\kilo\gram} reflects a practical middle ground: an order of magnitude less (\SI{10}{\kilo\gram}), corresponding to only \SI{1}{\kilo\gram} of \ac{MeSA} at this loading, would be too little to produce a meaningful release, whereas an order of magnitude more (\SI{1000}{\kilo\gram}) would exceed what can realistically be handled and distributed over the considered field. The mass is distributed equally among the $N$ sources; each source releases \SI{100}{\gram} of \ac{MeSA} (i.e., $M_{\infty} = \SI{100}{\gram}$ for each point source). The temporal release profile of each source follows~\eqref{eq:source_term_final}.
We investigate four \acp{TX} arrangements, all releasing the same total mass, to isolate the effect of spatial source placement on \ac{MeSA} coverage (see Fig.~\ref{fig:sim_scenario}):

\begin{itemize}
    \item \textbf{Central}: All $N$ sources are grouped together at a single point at the center of the deployment region, $(0, 0, 1)~\si{\meter}$.
    \item \textbf{Uniform}: The $100$ sources are arranged on a uniform $10 \times 10$ grid over the rectangular region $x \in [-10, 10]~\si{\meter}$, $y \in [-5, 5]~\si{\meter}$, at height $z_s = \SI{1}{\meter}$, forming a $\SI{20}{\meter} \times \SI{10}{\meter}$ deployment area centered at the origin.
    \item \textbf{Perimeter}: The sources are distributed along the perimeter of the same rectangular region, at $100$ points spaced uniformly around its boundary.
    \item \textbf{Four corners}: The sources are placed only at the four corners of the rectangle, with one quarter of the total number ($N/4$, i.e., $25$ sources grouped together) at each corner.
\end{itemize}

For each \ac{TX} arrangement, we further consider two ground boundary conditions at $z = 0$: a fully absorbing boundary ($\beta=-1$ in~\eqref{eq:cir_boundary_detail}), modeling rapid surface uptake of \ac{MeSA}, and a reflective no-flux boundary ($\beta=+1$), modeling a non-absorbing surface. In total, the study spans $3$ locations $\times$ $4$ dates $\times$ $4$ release times $\times$ $4$ \ac{TX} arrangements $\times$ $2$ boundary conditions, leading to $384$ different scenarios.

\subsection{\Ac{MeSA} Concentration Profiles}
Figure~\ref{fig:snapshots} shows the spatial distribution of the volume-integrated \ac{MeSA} mass obtained with~\eqref{eq:volume_convolution} for the ``central'' \ac{TX} arrangement in Erlangen on May $1$, 2025 and the absorbing ground boundary, at $t \in \{01\tcolon 00, 08\tcolon 00, 15\tcolon 00, 22\tcolon 00\}$ measured from the release starting at $00\tcolon 00$. Each sub-figure shows the cube layer $z \in [1, 2]~\si{\meter}$.

Over time, the region of elevated \ac{MeSA} mass consistently extends in the direction indicated by the wind-direction arrow in each panel, e.g., toward $-x$ at $t=01\tcolon 00$ and $t=15\tcolon 00$, but toward $+y$ at $t=22\tcolon 00$, confirming that the plume is displaced by the instantaneous wind. The difference between the highest and lowest \ac{MeSA} mass in the domain also changes over time. This difference is largest at $t = 08\tcolon 00$, when mass remains high in the plume near the source but stays very low in the far corner of the domain, away from the plume. By $t = 15\tcolon 00$, this difference becomes small, and the mass is instead spread almost uniformly across the domain. This is consistent with weaker turbulent mixing during the cooler morning hours, which preserves a tight concentration gradient, and stronger mixing around midday, which dilutes and homogenizes the field.

\subsection{Effective \ac{MeSA} Coverage}
We quantify the effective \ac{MeSA} coverage using the \ac{CEI} defined in~\eqref{eq:CEI_definition}, evaluated over the full simulation region $\Psi$. 
We consider a wide range of thresholds $C_{\mathrm{th}} \in 6.3\times\{10^{-6}, 10^{-5}, 10^{-4}, 10^{-3}, 10^{-2}\}~\si{\gram\per\cubic\meter}$.

\begin{figure}[t]
    \centering
    \includegraphics[width=\linewidth]{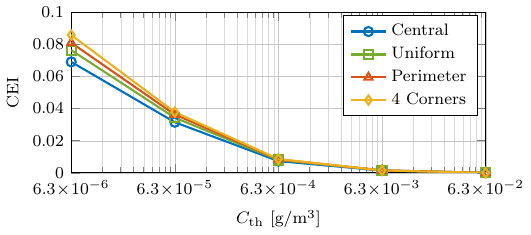}
    \caption{\small \ac{CEI} versus threshold concentration $C_{\mathrm{th}}$ for the four \ac{TX} arrangements (``central'', ``uniform'', ``perimeter'', and ``four corners''), in Geisenheim on May $1$, 2025, the absorbing ground boundary, and a release starting at $18\tcolon 00$. The \ac{CEI} is averaged over the full simulation region $\Psi$ (with $|\Psi| = \SI{1e5}{\cubic\meter}$) and over \SI{24}{\hour} after the release.}
    \label{fig:cei_scenarios}
\end{figure}
Figure~\ref{fig:cei_scenarios} shows the \ac{CEI} as a function of $C_{\mathrm{th}}$ for the four \ac{TX} arrangements, evaluated in Geisenheim on May $1$, 2025, for the absorbing ground boundary and a release at $18\tcolon 00$. First, it can be observed that the \ac{CEI} decreases monotonically with increasing $C_{\mathrm{th}}$ for all arrangements. For the lowest threshold, the four arrangements are clearly separated. It can be observed that the ``four corners'' arrangement attains the highest coverage, followed by the ``perimeter'' and ``uniform'' arrangements, while the ``central'' arrangement yields the lowest \ac{CEI}. This ordering reflects the influence of source placement. Distributing the sources over a wider spatial area spreads the \ac{MeSA} more effectively across the field, as concentrating all sources at a single central point leaves the field edges comparatively depleted. As $C_{\mathrm{th}}$ increases, the curves converge and the differences between the four considered arrangements become negligible: at the highest thresholds, coverage is small for all arrangements, because only the immediate vicinity of the sources reaches such high concentrations regardless of how the sources are distributed. These results indicate that the \ac{TX} arrangement is a relevant design parameter at low-to-moderate detection thresholds.

\begin{figure}[t]
    \centering
    \includegraphics[width=\linewidth]{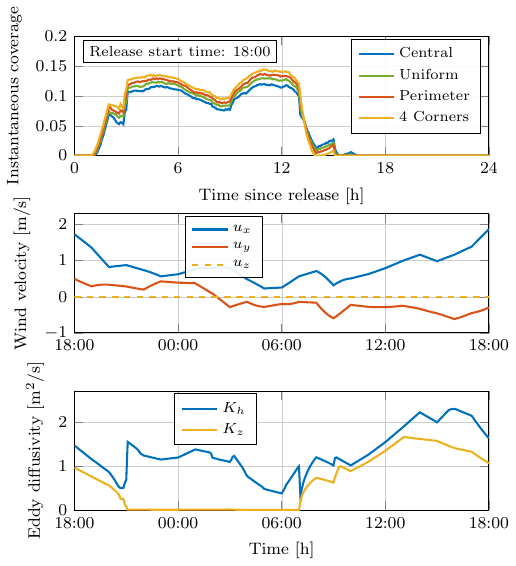}
    \caption{\small Top panel: instantaneous coverage, the spatial fraction of the field in which the \ac{MeSA} concentration exceeds the threshold, as a function of the time since the start of release, for the four considered \ac{TX} arrangements (``central'', ``uniform'', ``perimeter'', and ``four corners'') in Erlangen on August $1$, 2025, for the absorbing ground boundary, and a release starting at $18\tcolon 00$. The threshold is $C_{\mathrm{th}} = \SI{6.3e-6}{\gram\per\cubic\meter}$. Middle panel: the corresponding wind velocity components. Bottom panel: the corresponding eddy diffusion coefficients.}
    \label{fig:cei_time}
\end{figure}
Figure~\ref{fig:cei_time} shows, in the top panel, the instantaneous coverage as a function of the time elapsed since the \ac{MeSA} release, for the four considered \ac{TX} arrangements in Erlangen on August $1$, 2025, the absorbing ground boundary, a release starting at $18\tcolon 00$, and threshold $C_{\mathrm{th}} = \SI{6.3e-6}{\gram\per\cubic\meter}$. The instantaneous coverage is the spatial fraction of $\Psi$, where the \ac{MeSA} concentration exceeds $C_{\mathrm{th}}$ at a given time instant. Plotting the instantaneous coverage therefore illustrates how the effective coverage evolves over time. To make this connection explicit, the middle and bottom plot of Fig.~\ref{fig:cei_time} show respectively the wind velocity components~\eqref{eq:uniform_velocity} and the eddy diffusion coefficients~\eqref{eq:diagonal_diffusion} over the same time window.

After the start of the release at $18\tcolon 00$, the coverage rises rapidly. The Korsmeyer-Peppas release rate~\eqref{eq:source_term_final} is highest immediately after deployment, so \ac{MeSA} accumulates quickly in the field, and the fraction of the field above $C_{\mathrm{th}}$ grows accordingly. The coverage then remains high throughout the night, because both the wind velocity and the eddy diffusion coefficients are decreasing, so the released \ac{MeSA} is transported and diluted more slowly and stays concentrated in the field. 
From the early morning onward, the coverage decays and reaches zero by mid-morning, around $10\tcolon 30$. This decay results from two compounding effects. First, the microspheres are by then largely depleted, and their diminishing release rate can no longer sustain the concentration in the field (see Fig.~\ref{fig:release_curve}). Second, both the wind speed and the eddy diffusion coefficients rise in the morning, transporting and dispersing the remaining \ac{MeSA} out of the field more rapidly. As shown in the bottom panel of Fig.~\ref{fig:cei_time}, both are still well below their peak values at $10\tcolon 30$, and continue to increase into the afternoon, the wind speed reaching about $\SI{1.9}{\meter\per\second}$ by evening, and the horizontal eddy diffusion coefficient, $K_h = K_x = K_y$, peaking at about $\SI{2.3}{\square\meter\per\second}$ around $16\tcolon 00$, and the eddy diffusion coefficient in $z$ direction, $K_z$, peaking slightly earlier, around $13\tcolon 00$, at about $\SI{1.7}{\square\meter\per\second}$. The coverage therefore reaches zero well before the wind speed and the eddy diffusion coefficients reach their respective peaks. Throughout the period during which the coverage is non-zero, the ordering of the four arrangements is preserved, as shown in the top panel of Fig.~\ref{fig:cei_time}.

\begin{figure}[t]
    \centering
    \includegraphics[width=\linewidth]{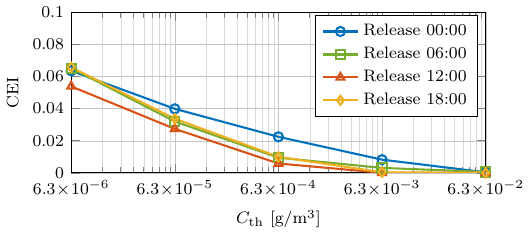}
    \caption{\small\Ac{CEI} versus threshold concentration $C_{\mathrm{th}}$ for the four release times and the ``uniform'' \ac{TX} arrangement in Bruckm\"uhl, May $1$, 2025, absorbing ground.}
    \label{fig:cei_releasetime}
\end{figure}
Figure~\ref{fig:cei_releasetime} examines the effect of the release time during the day on the \ac{CEI}. It shows the \ac{CEI} as a function of the threshold concentration $C_{\mathrm{th}}$ for the ``uniform'' \ac{TX} arrangement in Bruckm\"uhl on May $1$, 2025, for the absorbing ground boundary, and four release times.
Similar to Fig.~\ref{fig:cei_scenarios}, the \ac{CEI} decreases monotonically with $C_{\mathrm{th}}$ for every release time.
We observe that the release time has a clear influence on the coverage: starting the release at $00\tcolon 00$ attains the highest coverage, while the $12\tcolon 00$ release yields the lowest. The midday release coincides with the strongest convective turbulence, which leads to rapid dispersion of the \ac{MeSA}, reducing the \ac{CEI}. In contrast, the midnight release begins under weaker nocturnal mixing, so the \ac{MeSA} remains more concentrated and a larger spatiotemporal fraction of the field exceeds the threshold. The dependence of the \ac{CEI} on the release time demonstrates that also the deployment time is an important design parameter.

\begin{figure}[t]
    \centering
    \includegraphics[width=\linewidth]{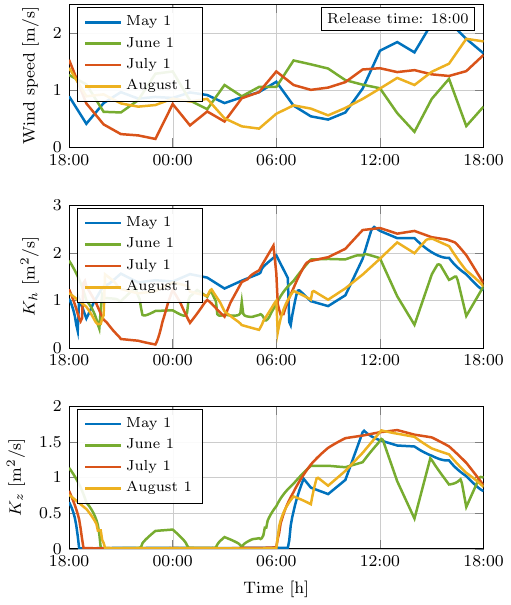}
    \caption{\small Wind speed magnitude and eddy diffusion coefficients $K_h$ ($=K_x=K_y$) and $K_z$ as functions of the time elapsed since the start of the release at $18\tcolon 00$, for four deployment dates in Erlangen: May $1$, June $1$, July $1$, and August $1$, 2025.}
    \label{fig:dates_meteo}
\end{figure}
Figure~\ref{fig:dates_meteo} shows the wind speed magnitude and the eddy diffusion coefficients $K_h$ ($=K_x=K_y$) and $K_z$ as a function of the time elapsed since the start of the release at $18\tcolon 00$, for four dates in Erlangen: May $1$, June $1$, July $1$, and August $1$, 2025. The wind speed remains moderate on all four dates, staying mostly between about \SI{0.1}{\meter\per\second} and \SI{1.5}{\meter\per\second} in the hours after release, with no extreme wind event on any of the four days; July $1$ has the calmest wind during the night after release, between about $20\tcolon 00$ and $03\tcolon 00$.

The eddy diffusion coefficients $K_h$ and $K_z$ follow a similar diurnal pattern on all four dates: both are lowest overnight and rise substantially during the following day. The clearest difference between dates occurs in the early hours after release, while a large fraction of the \ac{MeSA} is still being emitted according to the Korsmeyer-Peppas kinetics~\eqref{eq:peppas}: between about $20\tcolon 00$ and $23\tcolon 30$, $K_h$ on July $1$ drops to notably lower values than on the other three dates. Overnight, $K_z$ typically drops to near zero because nighttime radiative cooling suppresses the vertical turbulence that sustains it~\cite{Stull1988}.

\begin{figure}[t]
    \centering
    \includegraphics[width=\linewidth]{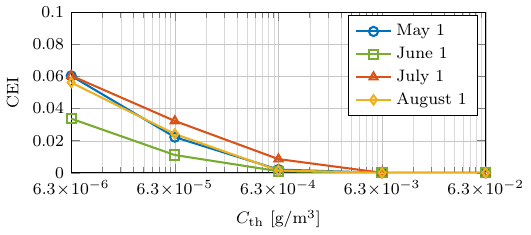}
    \caption{\small \Ac{CEI} versus threshold concentration $C_{\mathrm{th}}$ for four deployment dates and the ``perimeter'' \ac{TX} arrangement in Erlangen, absorbing ground, release start at $18\tcolon 00$.}
    \label{fig:cei_dates}
\end{figure}
Figure~\ref{fig:cei_dates} examines the \ac{CEI} on four different dates, whose meteorological parameters are shown in Fig.~\ref{fig:dates_meteo}. It shows the \ac{CEI} as a function of the threshold concentration $C_{\mathrm{th}}$ for the ``perimeter'' \ac{TX} arrangement in Erlangen and the absorbing ground boundary. A release starts at $18\tcolon 00$, for the four dates May $1$, June $1$, July $1$, and August $1$, 2025 is considered. Since the deployment geometry, release time, and total released mass are the same for the four considered cases, any difference between them is attributable solely to the meteorological conditions prevailing on each specific day. For low-to-moderate thresholds, the date has a significant influence: the release on July $1$ attains the highest coverage across most of the threshold range, while June $1$ release yields the lowest, with May $1$ and August $1$ falling in between and nearly coinciding. The spread between the best and worst date is substantial, at intermediate thresholds the coverage on July $1$ is roughly a factor of two to three larger than on June $1$. As shown in Fig.~\ref{fig:dates_meteo} and discussed above, this follows directly from the meteorological conditions in the hours after the release: the calm, weakly mixed early window on July $1$ lets the released \ac{MeSA} accumulate rather than being advected or diluted away, while the windy, strongly mixed early window on June $1$ has the opposite effect; May $1$ and August $1$ fall in between on both the early-window meteorology and the \ac{CEI}, consistent with how closely their curves coincide here. These results show that the deployment date matters. The meteorological conditions on the specific days examined differed enough to markedly change the effective coverage, indicating that, alongside the source arrangement and the release time, the choice of deployment day is a relevant design consideration. Selecting a favorable deployment day can markedly improve the effective coverage. Note that each date was chosen as the first day of its month rather than verified as meteorologically representative of that month, and that these results are based on a single year of data; the specific favorable days identified here may therefore not generalize to the month as a whole or to other years. In future studies, the behavior of the receivers, i.e., the antagonists, should also be taken into account, since it varies throughout the year and is subject to seasonal and temperature-dependent changes~\cite{Tougeron2020}. Respecting the receiver's behavior for the deployment-date choice is therefore also worth studying.

\subsection{Discussion}
The parameter space explored in this study, i.e., three locations, four dates, four \ac{TX} arrangements, four release times, and two ground boundary conditions, yields a large number of \ac{CEI} results that cannot be presented exhaustively in this paper. To make the complete dataset accessible, we release the underlying \ac{CEI} simulation data at~\cite{vakilipoor_2026_24157423}, and we have developed a web-based application, built on the Streamlit platform~\cite{Streamlit}, which is publicly available at~\cite{CEIApp}. The application allows the reader to select any combination of location, date, ground boundary, \ac{TX} arrangement, and release time, and displays the corresponding \ac{CEI} as a function of the threshold concentration $C_{\mathrm{th}}$, together with a summary of the best-performing configuration for each threshold. Multiple configurations can be overlaid to compare them directly.

Exploring the full dataset reveals two general trends that are not evident from any single result. First, regarding the release start time, the highest coverage is most often attained for a release start at $00\tcolon 00$, and in some cases for that at $06\tcolon 00$ or $18\tcolon 00$, whereas a midday release start at $12\tcolon 00$ is consistently not favorable. This indicates that deployment during periods of weaker convective mixing, typically at night, is generally preferable to deployment during periods of stronger convective mixing, typically around midday. We further observe that days with strong winds are unfavorable, as the \ac{MeSA} is advected out of the field before it can accumulate to exceed the threshold. Second, regarding the \ac{TX} arrangement, the ``four corners'' distribution generally yields the highest \ac{CEI} across the range of locations, dates, and release start times examined. The results of this paper provide readily implementable guidelines for practitioners: distributing the microspheres at the corners of the deployment region and starting the release during the night maximizes the effective coverage of \ac{MeSA} in the field. However, the preferable release start time should also be correlated with the active time of the targeted antagonists, an aspect that we leave for future work.

\section{Conclusion}\label{sec:conclusion}
In this paper, we proposed an \ac{MC} system for nature-inspired, sustainable pest control exploiting \ac{HIPV}-loaded microspheres for the attraction of antagonists in farming environments.
Based on experimental results, we characterized the release kinetics of \ac{MeSA} molecules encapsulated in microspheres, serving as \acp{TX} in the considered \ac{MC} system. We then developed a \ac{3D} advection-diffusion \ac{PDE} for \ac{MeSA} propagation in farming environments. 
We applied Reynolds decomposition and K-theory closure to obtain a Reynolds-averaged advection-diffusion equation with eddy diffusion coefficients. The wind and eddy diffusion coefficients were determined from meteorological data, with the eddy diffusion coefficients obtained via \ac{MOST}-based turbulence parameterizations.
For the derived \ac{PDE}, we developed a closed-form analytical solution for the \ac{MeSA} concentration, accounting for both absorbing and reflective ground boundary conditions.

To assess the performance of different practical deployment strategies, we introduced the \ac{CEI}, a metric that quantifies the time-averaged fraction of a volume in which the \ac{MeSA} concentration exceeds a given threshold. We evaluated the \ac{CEI} across four \ac{TX} arrangements, four release times, four dates, and three locations in Germany.
Our results revealed that both the spatial arrangement of the microspheres and the timing of their deployment have an influence on the effective coverage. 
To make the complete set of results accessible, we developed a web-based application that allows practitioners and researchers to explore the \ac{CEI} for any combination of location, date, ground boundary, \ac{TX} arrangement, and release time.

This paper lays the foundation for \ac{MC} in agriculture and reveals its potential for the design of novel pest-control strategies, e.g., to reduce dependence on chemical pesticides and enhance ecological balance. From this initial study, several topics for future research follow. First, we will extend the proposed framework by integrating antagonistic agents and investigating their behavioral responses to \ac{MeSA} gradients, which will allow the \ac{CEI} threshold to be linked directly to the chemoreceptor sensitivity of the antagonists or to the repellent threshold of herbivorous pests.
Moreover, we will investigate the influence of different microsphere formulations and \ac{MeSA} loadings, yielding different release profiles, on the overall coverage. In the future, we will also consider the re-emission of \ac{MeSA} by plants in response to the initially propagated \ac{MeSA}.
Furthermore, a practical deployment model tailored for different agricultural crops and their respective growth habits, also taking landscape characteristics into account, will be developed.

\section*{Acknowledgment}
This work was funded in part by the Germany Federal Ministry of Agriculture, Food and Regional Identity (Bundesministerium für Landwirtschaft, Ernährung und Heimat, BMLEH) and the Federal Organic Farming Scheme (Bundesprogramm Ökologischer Landbau, BÖL) under Grant 2823OE006, and by the German Research Foundation (Deutsche Forschungsgemeinschaft, DFG) under GRK 2950 – ProjectID 509922606 and under grant number SCHA 2350/4-1.

\appendices

\section{Reynolds Decomposition}\label{sec:Apnx_mean0}
In Reynolds decomposition, we decompose the instantaneous fields into a time-averaged component and a turbulent fluctuation
\begin{equation}
c(\mathbf{x},t) = \overline{c}(\mathbf{x},t) + c'(\mathbf{x},t).
\label{eq:reynolds_c}
\end{equation}
The time average is defined as
\begin{equation}
\overline{c}(\mathbf{x},t) = \frac{1}{T_{\mathrm{avg}}}\int_{t-T_{\mathrm{avg}}/2}^{t+T_{\mathrm{avg}}/2} c(\mathbf{x},\eta)\,\mathrm{d}\eta,
\label{eq:time_average_def}
\end{equation}
where the averaging interval $T_{\mathrm{avg}}$ is chosen long enough to smooth out the rapid turbulent fluctuations (seconds to minutes, see Section~\ref{sec:system}) but short enough to preserve the slower, e.g., diurnal, evolution of the mean fields~\cite{StephenBPope_2001}. Under this scale separation, the mean is effectively constant within the averaging interval, so that the time average operator satisfies the idempotency property used throughout this appendix. Taking the time average on both sides of~\eqref{eq:reynolds_c} yields
\begin{equation}
\overline{c}(\mathbf{x},t) = \overline{\overline{c}}(\mathbf{x},t) + \overline{c'}(\mathbf{x},t).
\end{equation}
Since the mean $\overline{c}(\mathbf{x},t)$ is constant in time by definition, $\overline{\overline{c}}(\mathbf{x},t) = \overline{c}(\mathbf{x},t)$. Therefore,
\begin{equation}
\overline{c}(\mathbf{x},t) = \overline{c}(\mathbf{x},t) + \overline{c'}(\mathbf{x},t).
\end{equation}
This consistency condition requires $\overline{c'}(\mathbf{x},t) = 0$. The same reasoning applies to the velocity components, $\overline{\mathbf{u}'}(\mathbf{x},t)$~\cite{StephenBPope_2001}. Thus, the turbulent fluctuation has zero mean by construction. This is not an empirical observation, but a defining property of the Reynolds decomposition itself~\cite{tennekes1972first}.

\section{\Ac{MeSA} Molecular Diffusion Coefficient}\label{ap:diffusion}
The molecular diffusion coefficient of \ac{MeSA} in air is estimated using the Chapman-Enskog theory for gas diffusion. To this end, the diffusion coefficient $D_{\mathrm{m}}$ of \ac{MeSA} can be obtained as follows~\cite[Equation 17.3-12]{Bird2002}
\begin{equation}
D_{\mathrm{m}} = \frac{0.0018583 \mathrm{T}^{3/2} \sqrt{\frac{1}{M_{\mathrm{MeSA}}} + \frac{1}{M_{\mathrm{Air}}}}}{P \sigma_{\mathrm{MeSA,Air}}^2 \Omega_D}\,,
\end{equation}
where $\mathrm{T} = \SI{298}{\kelvin}$ (\SI{25}{\degreeCelsius}), $P = \SI{1}{\atm}$, $M_{\mathrm{MeSA}} = \SI{152.149}{\gram\per\mol}$, and $M_{\mathrm{Air}} = \SI{28.97}{\gram\per\mol}$ are the temperature, pressure, molar mass of \ac{MeSA}, and molar mass of air, respectively. 
The average collision diameter $\sigma_{\mathrm{MeSA,Air}}$ is computed as $\sigma_{\mathrm{MeSA,Air}} = \frac{\sigma_{\mathrm{MeSA}} + \sigma_{\mathrm{Air}}}{2}$, with $\sigma_{\mathrm{Air}} = \SI{3.7}{\angstrom}$ for air and $\sigma_{\mathrm{MeSA}} \approx \SI{5.06}{\angstrom}$ for \ac{MeSA}, estimated from the molar volume of \ac{MeSA}, $V_{\mathrm{MeSA}} = \frac{M_{\mathrm{MeSA}}}{\rho_{\mathrm{MeSA}}} = \frac{152.149}{1.174} \approx \SI{129.51}{\cubic\centi\meter\per\mol}$, where $\rho_{\mathrm{MeSA}}$ is the density of \ac{MeSA} in $\si{\gram\per\cubic\centi\meter}$.
Assuming a collision integral of $\Omega_D \approx 1.0$, the diffusion coefficient of \ac{MeSA} follows as
$D_{\mathrm{m}} \approx \SI{0.101}{\square\centi\meter\per\second} \approx \SI{1.0e-5}{\square\meter\per\second}$.

\section{Number of Microspheres}\label{ap:N_HIPVs}
To determine the number of microspheres and \ac{MeSA} molecules in \SI{100}{\kilo\gram} of microspheres with \SI{10}{\percent} \ac{MeSA} loading, corresponding to \SI{10}{\kilo\gram} of \ac{MeSA}, we assume spherical microspheres with diameter $\mathrm{Dv}(50) = \SI{180}{\micro\meter}$, and a matrix material (hydrogenated sunflower oil) density of $\rho_{\text{matrix}} = \SI{0.9e3}{\kilo\gram\per\cubic\meter}$ at \SI{25}{\degreeCelsius}. The \ac{MeSA} density is $\rho_{\mathrm{MeSA}} = \SI{1.174e3}{\kilo\gram\per\cubic\meter}$, and its molar mass is $M_{\mathrm{MeSA}} = \SI{152.149}{\gram\per\mol}$. The microsphere volume is
\begin{equation}
V = \frac{4}{3} \pi r^3 = \frac{4}{3} \pi (9.0 \times 10^{-5})^3~\si{\cubic\meter} \approx \SI{3.054e-12}{\cubic\meter}\,.
\end{equation}
The density of a single microsphere is
\begin{align}
\begin{split}
\rho_{\text{eff}} =&\ 0.1 \times 1.174 \times 10^3~\si{\kilo\gram\per\cubic\meter} + 0.9 \times 0.9 \times 10^3~\si{\kilo\gram\per\cubic\meter} \\
=&\ \SI{927.4}{\kilo\gram\per\cubic\meter}\,.
\end{split}
\end{align}
The mass of one microsphere is
\begin{align}
\begin{split}
m = \rho_{\text{eff}} \cdot V =&\ 927.4~\si{\kilo\gram\per\cubic\meter} \times 3.054 \times 10^{-12}~\si{\cubic\meter} \\
\approx&\ \SI{2.832e-9}{\kilo\gram}\,.
\end{split}
\end{align}
Thus, for \SI{100}{\kilo\gram} of microspheres, the number of microspheres is
\begin{equation}
N = \frac{\SI{100}{\kilo\gram}}{2.832 \times 10^{-9}~\si{\kilo\gram}} \approx 3.531 \times 10^{10}.
\end{equation}
For \SI{10}{\kilo\gram} of \ac{MeSA}, the number of moles is
\begin{equation}
n = \frac{\SI{1e4}{\gram}}{152.149~\si{\gram\per\mol}} \approx \SI{65.73}{\mol}\,.
\end{equation}
Using Avogadro's number ($N_A = 6.022 \times 10^{23} \, \text{molecules}~\si{\per\mol}$), the number of \ac{MeSA} molecules, corresponding to \SI{10}{\kilo\gram} of \ac{MeSA} is
\begin{align}
\begin{split}
N_{\text{molecules}} =&\ 65.73~\si{\mol} \times 6.022 \times 10^{23}~\text{molecules}~\si{\per\mol} \\
\approx&\ 3.958 \times 10^{25}~\text{molecules}.
\end{split}
\end{align}
Finally, using $N$ and $N_{\text{molecules}}$, the average number of \ac{MeSA} molecules per microsphere follows as
\begin{align}
\begin{split}
\bar{N} = \frac{N_{\text{molecules}}}{N} =&\ \frac{3.958 \times 10^{25}~\text{molecules}}{3.531 \times 10^{10}~\text{microspheres}} \\
\approx&\ 1.121 \times 10^{15}~\text{molecules}\,\text{microsphere}^{-1}.
\end{split}
\end{align}

\section{Proofs of Lemmas in Section~\ref{sec:Analytical}}
\label{ap:proofs}

\subsection{Proof of Lemma~\ref{lem:impulse}}
\label{ap:proof_impulse}
Introduce the moving spatial coordinate
\begin{equation}\label{eq:MV1}
\boldsymbol{\xi} = \mathbf{x} - \mathbf{x}_s - \boldsymbol{\mu}(t;\tau), \quad \boldsymbol{\mu}(t;\tau) = \int_\tau^t \mathbf{u}(\eta) \, \mathrm{d}\eta ,
\end{equation}
and define the transformed concentration $\tilde{c}(\boldsymbol{\xi}, t) := c(\boldsymbol{\xi} + \mathbf{x}_s + \boldsymbol{\mu}(t;\tau), t)$. Since $\mathrm{d}\boldsymbol{\mu}/\mathrm{d}t = \mathbf{u}(t)$, the chain rule yields
\begin{equation}\label{eq:MV3}
\nabla_{\mathbf{x}} c = \nabla_{\boldsymbol{\xi}} \tilde{c}, \quad
\frac{\partial c}{\partial t} = \frac{\partial \tilde{c}}{\partial t} - \mathbf{u}(t) \cdot \nabla_{\boldsymbol{\xi}} \tilde{c}.
\end{equation}
Substituting into~\eqref{eq:pde_impulse_detail}, the advection terms cancel, yielding
\begin{equation}\label{eq:MovedDiffPDE}
\frac{\partial \tilde{c}}{\partial t} = K_x(t)\frac{\partial^2 \tilde{c}}{\partial \xi_x^2} + K_y(t)\frac{\partial^2 \tilde{c}}{\partial \xi_y^2} + K_z(t)\frac{\partial^2 \tilde{c}}{\partial \xi_z^2} + \delta^3(\boldsymbol{\xi}) \delta(t-\tau).
\end{equation}
Applying the spatial Fourier transform $\hat{\tilde{c}}(\bm{\omega}, t) = \mathcal{F}[\tilde{c}(\boldsymbol{\xi}, t)] = \int_{\mathbb{R}^3} \tilde{c}(\boldsymbol{\xi}, t) \, \mathrm{e}^{-\mathrm{j}\bm{\omega} \cdot \boldsymbol{\xi}} \, \mathrm{d}\boldsymbol{\xi}$, where $\bm{\omega} = (\omega_x, \omega_y, \omega_z)$, and using $\mathcal{F}[\partial^2 \tilde{c}/\partial \xi_i^2] = -\omega_i^2 \hat{\tilde{c}}$ and $\mathcal{F}[\delta^3(\boldsymbol{\xi})] = 1$, yields the \ac{ODE}
\begin{equation}
\frac{\mathrm{d}\hat{\tilde{c}}}{\mathrm{d}t} = -\big[ K_x(t) \omega_x^2 + K_y(t) \omega_y^2 + K_z(t) \omega_z^2 \big] \hat{\tilde{c}}\quad \text{for}~ t>\tau,\label{eq:FspaceODE}
\end{equation}
with $\hat{\tilde{c}}(\bm{\omega},\tau^+) = 1$, obtained by integrating the impulse across $t=\tau$. The solution to~\eqref{eq:FspaceODE} follows as
\begin{align}
\begin{split}
\hat{\tilde{c}}(\bm{\omega}, t) =&\ \exp\left[ -\int_\tau^t \big( K_x(\eta) \omega_x^2 + K_y(\eta) \omega_y^2 + K_z(\eta) \omega_z^2 \big) \mathrm{d}\eta \right] \\
=&\ \prod_{i=1}^{3} \exp\left[ -\tfrac{1}{2} \sigma_i^2(t;\tau) \omega_i^2 \right],
\end{split}
\label{eq:chattilde}
\end{align}
using $\sigma_i^2(t;\tau) = 2\int_\tau^t K_i(\eta)\,\mathrm{d}\eta$. Applying the inverse Fourier transform and exploiting separability of the dimensions gives a product of three independent \ac{1D} Gaussians,
\begin{align}
\begin{split}
\tilde{c}(\boldsymbol{\xi}, t) =&\ \prod_{i=1}^{3} \frac{1}{\sqrt{2\pi}\sigma_i(t;\tau)} \exp\left[ -\frac{\xi_i^2}{2\sigma_i^2(t;\tau)} \right] \\
=&\ \frac{\exp\!\left[-\frac{1}{2}\boldsymbol{\xi}^{\!\top}\boldsymbol{\Sigma}^{-1}(t;\tau)\boldsymbol{\xi}\right]}{(2\pi)^{3/2}\sqrt{\det\boldsymbol{\Sigma}(t;\tau)}},
\end{split}
\end{align}
with $\boldsymbol{\Sigma}(t;\tau) = \mathrm{diag}(\sigma_x^2(t;\tau),\sigma_y^2(t;\tau),\sigma_z^2(t;\tau))$. Returning to the original coordinates via $\boldsymbol{\xi} = \mathbf{x} - \mathbf{x}_s - \boldsymbol{\mu}(t;\tau)$ gives~\eqref{eq:cir_delayed_release}.

\subsection{Proof of Lemma~\ref{lem:bc}}
\label{ap:proof_bc}
Since $u_z(t) \equiv 0$ and the horizontal wind components do not depend on height~\eqref{eq:uniform_velocity}, the mean advective displacement $\boldsymbol{\mu}(t;\tau)$ in $x$ and $y$ is identical for the source $\mathbf{x}_s = (x_s,y_s,z_s)$ and its image $\mathbf{x}_s^{(\mathrm{i})} = (x_s,y_s,-z_s)$, so $G(\mathbf{x},t;\tau;\mathbf{x}_s)$ and $G(\mathbf{x},t;\tau;\mathbf{x}_s^{(\mathrm{i})})$ share the same $x$- and $y$-Gaussian components and differ only in the $z$-component $g(z;h) \propto \exp[-(z-h)^2/2\sigma_z^2(t;\tau)]$, evaluated at $h=z_s$ and $h=-z_s$ respectively. Hence, $G_\beta(\mathbf{x},t;\tau;\mathbf{x}_s) \propto g(z;z_s) + \beta\,g(z;-z_s)$. Since $g(z;h)$ is symmetric about $z=h$, we have $g(0;z_s) = g(0;-z_s)$ and $g'(0;z_s) = -g'(0;-z_s)$. Therefore, setting $\beta=-1$ causes the two terms to cancel at $z=0$, giving $G_{-1}|_{z=0} = 0$ and satisfying the Dirichlet condition~\eqref{eq:bc_ground_absorbing}; setting $\beta=+1$ causes the two $z$-derivatives to cancel at $z=0$, giving $\partial G_{+1}/\partial z|_{z=0} = 0$ and satisfying the Neumann condition~\eqref{eq:bc_ground_reflective}.

\subsection{Proof of Lemma~\ref{lem:volintegral}}
\label{ap:proof_volintegral}
As shown in the proof of Lemma~\ref{lem:bc}, $G_\beta$ factors into the $x$- and $y$-Gaussians of Lemma~\ref{lem:impulse} and the combination $g(z;z_s) + \beta\,g(z;-z_s)$, so the volume integral over $\Psi = [x_a,x_b]\times[y_a,y_b]\times[z_a,z_b]$ factors into a product of three \ac{1D} integrals. For each axis $i \in \{x,y,z\}$ and reference coordinate $h$, the standard Gaussian-to-error-function identity gives
\begin{align}
\Phi_i(t;\tau;h) = \int_{i_a}^{i_b} \frac{1}{\sqrt{2\pi}\sigma_i(t;\tau)} \exp\!\left[-\frac{(\xi-h-\mu_i(t;\tau))^2}{2\sigma_i^2(t;\tau)}\right] \mathrm{d}\xi ,
\end{align}
which evaluates to~\eqref{eq:phi_def}, i.e., the probability mass that a \ac{1D} Gaussian centered at $h + \mu_i(t;\tau)$ with variance $\sigma_i^2(t;\tau)$ falls within $[i_a, i_b]$. Applying this for $x$ and $y$ (with $h=x_s$ and $h=y_s$, respectively) and for $z$ (combining $h=z_s$ and $h=-z_s$ with weight $\beta$, per Lemma~\ref{lem:bc}) yields the three components of~\eqref{eq:volume_integral_rectangular_detail}.

\section{Wind and Eddy Diffusion Coefficients Retrieval}
\label{ap:meteorology}
This appendix details how the time-varying advection velocity $\mathbf{u}(t)$ and the eddy diffusion coefficients $K_x(t), K_y(t), K_z(t)$ used in Section~\ref{sec:simulation} are obtained. The procedure retrieves raw meteorological data from Open-Meteo ERA5~\cite{Zippenfenig_Open-Meteo_com_Weather_API}, derives the wind velocity components at source height via logarithmic profile correction, and computes the eddy diffusion coefficients using \ac{MOST}~\cite{Monin1954}.
\subsection{Meteorological Data Retrieval and Wind Time Series}
\label{ap:wind}
For each location and date, hourly meteorological data are retrieved from the Open-Meteo ERA5 archive~\cite{Zippenfenig_Open-Meteo_com_Weather_API}. The retrieved variables are the wind speed $U_{10}(t)$ measured at a height of \SI{10}{\meter}, the wind direction $\phi(t)$, the incoming shortwave radiation $R_g(t)$, the cloud cover $\lambda(t)$, the \SI{2}{\meter} air temperature $T_2(t)$, the surface pressure $p_{\mathrm{surf}}(t)$, and the \SI{2}{\meter} relative humidity $\mathrm{RH}(t)$. To obtain a series at the simulation time step $\Delta t = \SI{60}{\second}$, each hourly variable is linearly interpolated onto the uniform grid $t \in \{0, \Delta t, 2\Delta t, \dots\}$.

The horizontal wind velocity amplitude, $U_{10}(t)$, is measured at \SI{10}{\meter}. The wind direction, $\phi(t)$, follows the meteorological convention, so the Cartesian velocity components at \SI{10}{\meter} height are\footnote{The minus signs arise from the meteorological convention, in which $\phi$ denotes the direction the wind blows from. The $\sin$ and $\cos$ assignment follows from $\phi$ being measured clockwise from north.}
\begin{align}
u_{10,x}(t) &= -U_{10}(t)\,\sin\phi(t), \\
u_{10,y}(t) &= -U_{10}(t)\,\cos\phi(t), \\
u_{10,z}(t) &= 0,
\label{eq:wind_components}
\end{align}
consistent with the assumption of zero mean vertical velocity established in Section~\ref{sec:system}.
Then, the reference wind speed $\mathbf{u}_{10}(t)=(u_{10,x}(t), u_{10,y}(t), u_{10,z}(t))$ is converted from the $z_{\mathrm{ref}} = \SI{10}{\meter}$ measurement height down to the source height $z_s = \SI{1}{\meter}$ using the neutral logarithmic wind profile~\eqref{eq:log_profile} to obtain $\mathbf{u}(t)$.
\subsection{Eddy Diffusion Coefficients via Monin-Obukhov Similarity Theory}
\label{ap:most}
The eddy diffusion coefficients are derived based on \ac{MOST}, which relates near-surface turbulent transport to the surface momentum and heat fluxes through the friction velocity, $u_\ast(t)$, and the Obukhov length, $L(t)$. The computation involves three steps that build on one another: first, the sensible heat flux, i.e., the heat exchanged directly between the ground and the air above it because one is warmer than the other, is derived from the net radiation at the surface; second, this heat flux drives an iterative solution for $u_\ast(t)$ and $L(t)$, which characterize the near-surface turbulence and atmospheric stability; and third, $u_\ast(t)$ and $L(t)$ are used to obtain the eddy diffusion coefficients.
\paragraph{Sensible heat flux from net radiation}
In this step, the sensible heat flux $H(t)$ is computed in two stages. First, the net radiation reaching the ground, that is, the sunlight the surface absorbs during the day, minus the heat the ground constantly loses as it radiates warmth into the sky is estimated. Second, this net radiation is converted into the sensible heat flux using a day/night rule that converts a different fraction of the net radiation into sensible heat for day versus night.
The net radiation at the surface is estimated as~\cite{Brutsaert1982}
\begin{equation}
R_n(t) = (1 - \alpha)\,R_g(t) + L_{\mathrm{net}}(t),
\label{eq:net_radiation}
\end{equation}
where $\alpha = 0.23$ is the surface albedo\footnote{Surface albedo is the fraction of incoming sunlight a surface reflects rather than absorbs, ranging from 0 (fully absorbing) to 1 (fully reflecting).} (corresponding to green grass~\cite{nasa_earthdata_albedo}) and $L_{\mathrm{net}}(t)$ is the net long-wave radiation, parameterized following the Brunt-type formulation~\cite{Brunt1932}
\begin{align}
\begin{split}
L_{\mathrm{net}}(t) =&\ -\sigma_{\mathrm{SB}}\,T_2^4(t)\,(a_{\mathrm{Br}} - b_{\mathrm{Br}}\sqrt{e_a(t)}) \\
&\times \Big(1 - c_{\mathrm{Br}}\,\big(\lambda(t)/100\big)^{p_{\mathrm{Br}}}\Big),
\end{split}
\label{eq:longwave_generic}
\end{align}
where $\sigma_{\mathrm{SB}} = \SI{5.67e-8}{\watt\per\meter\squared\per\kelvin\tothe{4}}$ is the Stefan-Boltzmann constant, $\lambda(t)$ is the cloud cover, $a_{\mathrm{Br}} = 0.52$, $b_{\mathrm{Br}} = 0.065$, $c_{\mathrm{Br}} = 0.75$, and $p_{\mathrm{Br}} = 3.4$ are empirically determined coefficients~\cite{Brunt1932}, and $e_a(t)$ is the actual water vapor pressure obtained from the saturation vapor pressure $e_s(t)$ and the relative humidity~\cite{Bolton1980}
\begin{equation}
e_s(t) = 6.112\,\exp\!\left(\frac{17.67\,T_2(t)}{T_2(t) + 243.5}\right),
\label{eq:vapor_pressure}
\end{equation}
\begin{equation}
    e_a(t) = e_s(t)\,\frac{\mathrm{RH}(t)}{100}.
\end{equation}
The sensible heat flux $H(t)$ is then obtained from the net radiation at the surface $R_n(t)$~\eqref{eq:net_radiation} using a simplified flux-partitioning coefficient that switches smoothly between daytime and nighttime regimes, capturing the diurnal sign change of $H(t)$ (upward during the day, downward at night)~\cite{AERMOD}
\begin{equation}
H(t) = w_d(t)\,\eta_d\,R_n(t) + \big(1 - w_d(t)\big)\,\eta_n\,|R_n(t)|,
\label{eq:heat_flux}
\end{equation}
where $\eta_d = 0.3$ and $\eta_n = -0.1$ are the daytime and nighttime partitioning coefficients, chosen so that the sensible heat flux is a representative fraction of the available net radiation, and $w_d(t)$ is a smooth day/night weight defined as~\cite{AERMOD,Hanna1982}
\begin{equation}
w_d(t) = \max\left(0, \min\left(1, \frac{R_g(t) - 5}{20}\right)\right),
\label{eq:day_night_weight}
\end{equation}
which linearly increases from $0$ (night, $R_g(t) < \SI{5}{\watt\per\meter\squared}$) to $1$ (day, $R_g(t) > \SI{25}{\watt\per\meter\squared}$) as incoming shortwave radiation increases.

\paragraph{Friction velocity and Obukhov length}
In this step, two quantities that describe the turbulence near the ground are computed: the friction velocity $u_\ast(t)$ and the Obukhov length $L(t)$~\cite{Monin1954}. The friction velocity is a velocity scale that captures how strongly the wind dragging over the surface stirs up turbulence. The Obukhov length is the height above the ground at which wind-driven (mechanical) turbulence and heat-driven (buoyant) turbulence contribute equally; below this height wind-driven turbulence dominates, while above it heat-driven turbulence dominates. Using the sensible heat flux $H(t)$ from the previous step, both quantities are obtained together through an iteration that alternates between updating $L(t)$ and refining $u_\ast(t)$ until the values converge. The iteration uses the stability parameter $\zeta = z/L(t)$, which measures atmospheric stratification: $\zeta < 0$ is unstable (convective), where surface heating makes the near-surface air buoyant and drives strong thermally-driven mixing; $\zeta = 0$ is neutral, where turbulence is generated purely mechanically by wind shear with no buoyancy contribution; and $\zeta > 0$ is stable (suppressed turbulence), where surface cooling leaves denser air near the ground, which resists vertical motion and damps turbulence.
The iteration begins with a neutral initial guess (assuming no stratification effect)
\begin{equation}
u_\ast^{(0)} = \frac{\kappa\,U_{10}}{\ln(z_{\mathrm{ref}}/z_0)},
\label{eq:ustar_neutral}
\end{equation}
where $\kappa = 0.4$ is the von Kármán constant and $z_0 = \SI{0.05}{\meter}$ is the roughness length~\cite{Foken2006}. In each iteration $q$, the Obukhov length is updated as~\cite[Equation 26]{Obukhov1971}
\begin{equation}
L^{(q)} = -\frac{(u_\ast^{(q)})^3\,\rho_a(t)\,c_p\,T_2(t)}{\kappa\,g\,H(t)},
\label{eq:obukhov}
\end{equation}
where $\rho_a(t)$ is the air density, $c_p = \SI{1005}{\joule\per\kilo\gram\per\kelvin}$, and $g = \SI{9.81}{\meter\per\square\second}$.
The air density in the Obukhov length calculation follows from the ideal gas law,
\begin{equation}
\rho_a(t) = \frac{p_{\mathrm{surf}}(t)}{R_d\,T_2(t)},
\label{eq:air_density}
\end{equation}
where $R_d = \SI{287.05}{\joule\per\kilo\gram\per\kelvin}$ denotes the specific gas constant for dry air~\cite{wikipedia_gas_constant}.

Then, the friction velocity is refined using the stability-corrected logarithmic law~\cite{Paulson1970} given by
\begin{equation}
u_\ast^{(q+1)} = \frac{\kappa\,U_{10}}{\ln(z_{\mathrm{ref}}/z_0) - \psi_m(z_{\mathrm{ref}}/L^{(q)}) + \psi_m(z_0/L^{(q)})}.
\label{eq:ustar_corrected}
\end{equation}
The stability correction function for momentum $\psi_m(\zeta)$ follows the Businger-Dyer parameterization in the form revised by~\cite{Hogstrom1988}. For unstable conditions ($\zeta < 0$), it is given by
\begin{equation}
\psi_m(\zeta) = 2\ln\!\left(\frac{1+\chi}{2}\right) + \ln\!\left(\frac{1+\chi^2}{2}\right) - 2\arctan(\chi) + \frac{\pi}{2},
\end{equation}
where $\chi = (1 - 19.3\,\zeta)^{1/4}$, and for stable conditions ($\zeta > 0$), it reduces to $\psi_m(\zeta) = -5\,\zeta$.
The iteration continues until $|u_\ast^{(q+1)} - u_\ast^{(q)}| < \SI{1e-4}{\meter\per\second}$.

\paragraph{Eddy diffusion coefficients}
In this step, the three eddy diffusion coefficients used in the simulation, $K_x(t)$, $K_y(t)$, and $K_z(t)$, are obtained. Using $u_\ast(t)$ and $L(t)$ from the previous step, the diffusion coefficient in the $z$ direction, $K_z(t)$, is computed first from the \ac{MOST} flux-profile relationship. The diffusion coefficients in the $x$ and $y$ directions, $K_x(t)$ and $K_y(t)$, are then obtained from the Hanna similarity parameterization.
The eddy diffusion coefficient in the $z$ direction is obtained from the flux-profile relationship in \ac{MOST}
\begin{equation}
K_z(z, t) = \frac{\kappa\,u_\ast(t)\,z}{\phi_h\big(z/L(t)\big)},
\label{eq:kz_profile}
\end{equation}
where $\phi_h(\zeta)$ is the dimensionless heat-transfer similarity function, taken here in the revised Businger-Dyer form~\cite{Hogstrom1988}. For unstable conditions ($\zeta < 0$), it is given by
\begin{equation}
\phi_h(\zeta) = 0.95\,(1 - 11.6\,\zeta)^{-1/2},
\end{equation}
and for stable conditions ($\zeta > 0$), it becomes
\begin{equation}
\phi_h(\zeta) = 0.95 + 7.8\,\zeta.
\end{equation}
Because the analytical solution assumes spatially uniform $K_z(t)$ (see Section~\ref{sec:system}), the profile is averaged over the layer $[z_0, L_z]$. Here, $z_0 = \SI{0.05}{\meter}$ is the roughness length, taken as the practical lower limit below which the surface-layer similarity relations no longer apply, and $L_z = \SI{10}{\meter}$ is the top of the layer. Hence, the eddy diffusion coefficient in $z$ direction can be computed as follows:
\begin{equation}
K_z(t) = \frac{1}{L_z - z_0}\int_{z_0}^{L_z} K_z(z, t)\,\mathrm{d}z.
\label{eq:kz_averaged}
\end{equation}
This integral is evaluated numerically using the trapezoidal rule on a uniform grid of $50$ points spanning $[z_0, L_z]$.
The along-wind and cross-wind eddy diffusion coefficients, $K_u(t)$ and $K_v(t)$, follow the Hanna similarity parameterization~\cite{Hanna1982}, in which the diffusion coefficient in each direction is expressed as the product of two factors, a velocity-fluctuation variance and a Lagrangian time scale (see~\eqref{eq:kuv_hanna} below). The first factor is therefore the square of the standard deviations of the horizontal velocity fluctuations, $\sigma_u(z,t)$ and $\sigma_v(z,t)$, which quantify the intensity of the turbulent stirring in the along-wind and cross-wind directions. Because the turbulence intensity depends on the atmospheric stability, each standard deviation is obtained by blending three regime-specific expressions, weighted by the stability parameter $\zeta$~\cite{Hanna1982},
\begin{align}
\begin{split}
\sigma_u(z,t) =& w_{\text{neut}}(z,t)\, \sigma_{u,\text{neut}}(t) + w_{\text{unst}}(z,t)\, \sigma_{u,\text{unst}}(z,t) \\& +w_{\text{stab}}(z,t)\, \sigma_{u,\text{stab}}(z,t),
\end{split}
\end{align}
\begin{align}
\begin{split}
\sigma_v(z,t) =& w_{\text{neut}}(z,t)\, \sigma_{v,\text{neut}}(t) + w_{\text{unst}}(z,t)\, \sigma_{v,\text{unst}}(z,t) \\&+ w_{\text{stab}}(z,t)\, \sigma_{v,\text{stab}}(z,t),
\end{split}
\label{eq:hanna_blend}
\end{align}
where $\sigma_{u,\text{neut}}$, $\sigma_{u,\text{unst}}$, and $\sigma_{u,\text{stab}}$ (and, analogously, $\sigma_{v,\text{neut}}$, $\sigma_{v,\text{unst}}$, $\sigma_{v,\text{stab}}$) are the near-neutral, unstable, and stable regime-specific expressions for the velocity-fluctuation standard deviations, respectively and $w_{\text{neut}}(z,t), w_{\text{unst}}(z,t)$, and $w_{\text{stab}}(z,t)$ are the corresponding stability-dependent blending weights; both are defined next.
In near-neutral conditions ($\zeta \approx 0$), the fluctuations scale directly with the friction velocity~\cite{Hanna1982,Stohl2005},
\begin{equation}
\sigma_{u,\text{neut}}(t) = 2.0\, u_\ast(t), \quad \sigma_{v,\text{neut}}(t) = 1.3\, u_\ast(t).
\label{eq:hanna_neutral}
\end{equation}
In unstable, convective conditions ($\zeta < 0$), buoyant plumes enhance the fluctuations, which then also depend on the depth of the convective layer~\cite{Stohl2005},
\begin{align}
\sigma_{u,\text{unst}}(z,t) &= u_\ast(t) \left( 12 - \frac{0.5\, z_{\mathrm{mix}}(t)}{L(t)} \right)^{1/3}, \\
\sigma_{v,\text{unst}}(z,t) &= \sigma_{u,\text{unst}}(z,t),
\label{eq:hanna_unstable}
\end{align}
where $z_{\mathrm{mix}}(t)$ is the boundary-layer height. The boundary-layer height varies over the day and is interpolated between a nocturnal and a daytime convective value using the day/night weight $w_d(t)$~\cite{Holzworth1972},
\begin{equation}
z_{\mathrm{mix}}(t) = z_{\mathrm{mix,min}} + (z_{\mathrm{mix,max}} - z_{\mathrm{mix,min}})\,w_d(t),
\label{eq:zi_height}
\end{equation}
with $z_{\mathrm{mix,min}} = \SI{100}{\meter}$ and $z_{\mathrm{mix,max}} = \SI{1500}{\meter}$.
In stable conditions ($\zeta > 0$), the turbulence is suppressed and the fluctuations decrease with height toward the top of the boundary layer~\cite{Stohl2005}, i.e.,
\begin{align}
\sigma_{u,\text{stab}}(z,t) &= 2.0 \, u_\ast(t) \left( 1 - \frac{z}{z_{\mathrm{mix}}(t)} \right), \\
\sigma_{v,\text{stab}}(z,t) &= 1.3 \, u_\ast(t) \left( 1 - \frac{z}{z_{\mathrm{mix}}(t)} \right).
\label{eq:hanna_stable}
\end{align}

Having specified the expressions for the velocity-fluctuation standard deviations for all three regimes, we now define the weights that blend them. Atmospheric stability is conventionally classified into discrete regimes according to the magnitude of the stability parameter $\zeta = z/L(t)$~\cite{Golder1972}. Rather than assigning a single discrete regime, we mix the three regime-specific expressions continuously, with weights depending on the magnitude of $\zeta$, so that the near-neutral expression dominates close to neutral and the non-neutral expression becomes relevant as stratification strengthens, avoiding discontinuities as the atmosphere transitions between stability states. The neutral weight is given by
\begin{equation}
w_{\text{neut}}(z,t) =
\begin{cases}
1,        & |\zeta| < 0.05, \\
1 - w_b(z,t),  & 0.05 \leq |\zeta| \leq 0.5, \\
0,        & |\zeta| > 0.5,
\end{cases}
\label{eq:hanna_weights}
\end{equation}
where the transition weight $w_b(z,t)$ increases logarithmically from $0$ to $1$ across the transition zone,
\begin{equation}
w_b(z,t) = \frac{\log_{10}|\zeta| - \log_{10}(0.05)}{\log_{10}(0.5) - \log_{10}(0.05)}.
\label{eq:wb}
\end{equation}
The remaining weight is assigned to whichever non-neutral regime is active, selected by the sign of $\zeta$, so that the three weights sum to one. When $\zeta < 0$ the unstable expression is active, giving $w_{\text{unst}}(z,t) = 1 - w_{\text{neut}}(z,t)$ and $w_{\text{stab}}(z,t) = 0$; when $\zeta > 0$ the stable expression is active, giving $w_{\text{stab}}(z,t) = 1 - w_{\text{neut}}(z,t)$ and $w_{\text{unst}}(z,t) = 0$.

The second factor in the product defining $K_u(t)$ and $K_v(t)$, the along-wind and cross-wind eddy diffusion coefficients, is the Lagrangian time scale, denoted $T_{Lu}(t)$ and $T_{Lv}(t)$ for the along-wind and cross-wind directions, respectively. It quantifies the duration over which turbulent velocity fluctuations remain correlated in time. Following the length-scale approach of~\cite{Hanna1982} as implemented in the \ac{AERMOD} dispersion model~\cite{AERMOD}, the horizontal Lagrangian time scale is expressed as a turbulence length scale $\ell(t)$ divided by the corresponding velocity standard deviation. The length scale is set by the mixing height, $\ell(t) = z_{\mathrm{mix}}(t)/\gamma$, with the empirical constant $\gamma = 78$ calibrated against the Prairie Grass field experiment~\cite{AERMOD}. Evaluating the velocity standard deviations at the mid-layer reference height $z_{\mathrm{ref}} = L_z/2 = \SI{5}{\meter}$ and assuming the along-wind and cross-wind time scales are equal gives
\begin{align}
T_{Lu}(t) &= \frac{z_{\mathrm{mix}}(t)}{\gamma\,\sigma_u(z_{\mathrm{ref}},t)}, \\
T_{Lv}(t) &= \frac{z_{\mathrm{mix}}(t)}{\gamma\,\sigma_v(z_{\mathrm{ref}},t)},
\label{eq:lagrangian_timescale}
\end{align}
where $z_{\mathrm{mix}}(t)$ is the boundary-layer height defined in~\eqref{eq:zi_height} and $\sigma_u(z_{\mathrm{ref}},t)$ and $\sigma_v(z_{\mathrm{ref}},t)$ are the velocity standard deviations at the reference height.

Finally, $K_u(t)$ and $K_v(t)$, the along-wind and cross-wind eddy diffusion coefficients, are formed as the product of the velocity variance and the corresponding Lagrangian time scale,
\begin{equation}
K_u(t) = \sigma_u^2(z_{\mathrm{ref}},t)\,T_{Lu}(t),
\end{equation}
\begin{equation}
K_v(t) = \sigma_v^2(z_{\mathrm{ref}},t)\,T_{Lv}(t).
\label{eq:kuv_hanna}
\end{equation}
As discussed in Section~\ref{sec:system}, we combine $K_u(t)$ and $K_v(t)$ by their arithmetic mean to form a single isotropic horizontal value,
\begin{equation}
K_h(t) = \frac{K_u(t) + K_v(t)}{2},
\label{eq:kh_isotropic}
\end{equation}
which we use for both horizontal directions, $K_x(t) = K_y(t) = K_h(t)$, keeping the diffusion tensor~\eqref{eq:diagonal_diffusion} diagonal and so preserving the closed-form \ac{CIR} derivation.
To confirm that the simplified meteorological parameterization yields physically realistic results, we verified the derived wind and eddy diffusion coefficient time series against established surface-layer ranges~\cite{Stull1988}. Across the considered sites, the near-surface wind speeds are on the order of \SIrange{1}{2}{\meter\per\second}, and the eddy diffusion coefficients span the expected surface-layer envelope. The component in the $z$ direction, $K_z(t)$, ranges from approximately \SI{0.01}{\square\meter\per\second} under stable nighttime conditions to above \SI{1}{\square\meter\per\second} during daytime convection, exhibiting a pronounced diurnal cycle in which daytime values are roughly two order of magnitude larger than nighttime values. The diffusion coefficients in the $x$ and $y$ directions exceed that in $z$ direction by a factor of about two on average, consistent with the buoyancy-induced anisotropy discussed in Section~\ref{sec:Analytical} and with reported surface-layer turbulence anisotropy~\cite[Section~4.1.5-4.1.6]{AERMOD}. These results confirm that the proposed parameterization reproduces the correct magnitude, anisotropy, and diurnal structure of surface-layer turbulence.

\ifCLASSOPTIONcaptionsoff
  \newpage
\fi
\bibliographystyle{IEEEtran}
\bibliography{Bibliography}

\begin{thebibliography}{10}
\providecommand{\url}[1]{#1}
\csname url@samestyle\endcsname
\providecommand{\newblock}{\relax}
\providecommand{\bibinfo}[2]{#2}
\providecommand{\BIBentrySTDinterwordspacing}{\spaceskip=0pt\relax}
\providecommand{\BIBentryALTinterwordstretchfactor}{4}
\providecommand{\BIBentryALTinterwordspacing}{\spaceskip=\fontdimen2\font plus
\BIBentryALTinterwordstretchfactor\fontdimen3\font minus \fontdimen4\font\relax}
\providecommand{\BIBforeignlanguage}[2]{{%
\expandafter\ifx\csname l@#1\endcsname\relax
\typeout{** WARNING: IEEEtran.bst: No hyphenation pattern has been}%
\typeout{** loaded for the language `#1'. Using the pattern for}%
\typeout{** the default language instead.}%
\else
\language=\csname l@#1\endcsname
\fi
#2}}
\providecommand{\BIBdecl}{\relax}
\BIBdecl

\bibitem{vakilipoor2025mc}
F.~Vakilipoor, N.~Hirschmann, J.~Schladt, S.~Schwab, A.~Reineke, R.~Schober, K.~Castiglione, and M.~Sch\"{a}fer, ``{MC for Agriculture: A Framework for Nature-inspired Sustainable Pest Control},'' in \emph{Proc. 12th ACM Int. Conf. Nanoscale Comput. Commun. (NANOCOM)}, 2025, p. 104–110.

\bibitem{Nakano2024}
T.~Nakano, A.~Eckford, and T.~Haraguchi, \emph{{Molecular Communication}}, 2nd~ed.\hskip 1em plus 0.5em minus 0.4em\relax Cambridge, UK: Cambridge University Press, 2024.

\bibitem{Akyildiz2008}
I.~F. Akyildiz, F.~Brunetti, and C.~Blázquez, ``{Nanonetworks: A New Communication Paradigm},'' \emph{Comput. Netw.}, vol.~52, no.~12, pp. 2260--2279, 2008.

\bibitem{Farsad2016}
N.~Farsad, H.~B. Yilmaz, A.~Eckford, C.-B. Chae, and W.~Guo, ``{A Comprehensive Survey of Recent Advancements in Molecular Communication},'' \emph{IEEE Commun. Surveys Tuts.}, vol.~18, no.~3, pp. 1887--1919, 2016.

\bibitem{CAMconf}
M.~Sch\"{a}fer, A.~Ettner-Sitter, L.~Brand, S.~Lotter, F.~Vakilipoor, T.~Aung, S.~Haerteis, and R.~Schober, ``{The Chorioallantoic Membrane Model: A 3D in vivo Testbed for Design and Analysis of MC Systems},'' in \emph{Proc. 11th ACM Int. Conf. Nanoscale Comput. Commun. (NANOCOM)}, 2024, p. 47–53.

\bibitem{FELICETTI201627}
L.~Felicetti, M.~Femminella, G.~Reali, and P.~Liò, ``{Applications of Molecular Communications to Medicine: A Survey},'' \emph{Nano Commun. Netw.}, vol.~7, pp. 27--45, 2016.

\bibitem{SCAZZOLI2024100510}
D.~Scazzoli, F.~Vakilipoor, and M.~Magarini, ``{Molecular Communication Data Augmentation and Deep Learning Based Detection},'' \emph{Nano Commun. Netw.}, vol.~40, p. 100510, 2024.

\bibitem{Jamali2019}
V.~Jamali, A.~Ahmadzadeh, W.~Wicke, A.~Noel, and R.~Schober, ``{Channel Modeling for Diffusive Molecular Communication—A Tutorial Review},'' \emph{Proc. IEEE}, vol. 107, no.~7, pp. 1256--1301, 2019.

\bibitem{Lukasclosed}
L.~Brand, F.~Vakilipoor, S.~Botsch, T.~Jakumeit, S.~Lotter, R.~Schober, and M.~Sch\"{a}fer, ``{Closed-Loop Molecular Communication with Local and Global Degradation: Modeling and ISI Analysis},'' in \emph{Proc. 12th ACM Int. Conf. Nanoscale Comput. Commun. (NANOCOM)}, 2025, p. 116–122.

\bibitem{Ruzzante2023}
B.~Ruzzante, A.~Piscopo, S.~Salo, M.~Magarini, and G.~Candiani, ``{The Influence of Plasmodesmata Number and Opening State on Molecular Transports in Plants},'' \emph{IEEE Trans. Mol. Biol. Multi-Scale Commun.}, vol.~9, no.~3, pp. 329--333, 2023.

\bibitem{Faure2009}
D.~Faure, D.~Vereecke, and J.~H.~J. Leveau, ``{Molecular Communication in the Rhizosphere},'' \emph{Plant Soil}, vol. 321, no.~1, pp. 279--303, 2009.

\bibitem{SharifiPLANTS}
R.~Sharifi and C.-M. Ryu, ``{Social Networking in Crop Plants: Wired and Wireless Cross-Plant Communications},'' \emph{Plant Cell Environ.}, vol.~44, no.~4, pp. 1095--1110, 2021.

\bibitem{Aktas_odor}
D.~Aktas, B.~E. Ortlek, M.~Civas, E.~Baradari, A.~B. Kilic, F.~E. Bilgen, A.~S. Okcu, M.~Whitfield, O.~Cetinkaya, and O.~B. Akan, ``{Odor-Based Molecular Communications: State-of-the-Art, Vision, Challenges, and Frontier Directions},'' \emph{IEEE Commun. Surveys Tuts.}, vol.~27, no.~4, pp. 2658--2692, 2025.

\bibitem{CurtisPESTLOSS}
C.~A. Deutsch, J.~J. Tewksbury, M.~Tigchelaar, D.~S. Battisti, S.~C. Merrill, R.~B. Huey, and R.~L. Naylor, ``{Increase in Crop Losses to Insect Pests in a Warming Climate},'' \emph{Science}, vol. 361, no. 6405, pp. 916--919, 2018.

\bibitem{BAKER2020104095}
B.~P. Baker, T.~A. Green, and A.~J. Loker, ``{Biological Control and Integrated Pest Management in Organic and Conventional Systems},'' \emph{Biol. Control}, vol. 140, pp. 095--104, 2020.

\bibitem{Douglasagroecosystem}
M.~R. Douglas, J.~R. Rohr, and J.~F. Tooker, ``{Neonicotinoid Insecticide Travels Through a Soil Food Chain, Disrupting Biological Control of Non-target Pests and Decreasing Soya Bean Yield},'' \emph{J. Appl. Ecol.}, vol.~52, no.~1, pp. 250--260, 2015.

\bibitem{Pisa2015}
L.~W. Pisa, V.~Amaral-Rogers, L.~P. Belzunces, J.~M. Bonmatin, C.~A. Downs, D.~Goulson, D.~P. Kreutzweiser, C.~Krupke, M.~Liess, M.~McField, C.~A. Morrissey, D.~A. Noome, J.~Settele, N.~Simon-Delso, J.~D. Stark, J.~P. Van~der Sluijs, H.~Van~Dyck, and M.~Wiemers, ``{Effects of Neonicotinoids and Fipronil on Non-target Invertebrates},'' \emph{Environ. Sci. Pollut. Res.}, vol.~22, no.~1, pp. 68--102, 2015.

\bibitem{SPARKS2015122}
T.~C. Sparks and R.~Nauen, ``{IRAC: Mode of Action Classification and Insecticide Resistance Management},'' \emph{Pestic. Biochem. Physiol.}, vol. 121, pp. 122--128, 2015, insecticide and Acaricide Modes of Action and their Role in Resistance and its Management.

\bibitem{Baldwin2006}
I.~T. Baldwin, R.~Halitschke, A.~Paschold, C.~C. von Dahl, and C.~A. Preston, ``{Volatile Signaling in Plant-Plant Interactions: "Talking Trees" in the Genomics Era},'' \emph{Science}, vol. 311, no. 5762, pp. 812--815, 2006.

\bibitem{Heil2010}
M.~Heil and R.~Karban, ``{Explaining Evolution of Plant Communication by Airborne Signals},'' \emph{Trends Ecol. Evol.}, vol.~25, no.~3, pp. 137--144, 2010.

\bibitem{Turlings2018}
T.~C. Turlings and M.~Erb, ``{Tritrophic Interactions Mediated by Herbivore-Induced Plant Volatiles: Mechanisms, Ecological Relevance, and Application Potential},'' \emph{Annu. Rev. Entomol.}, vol.~63, no. Volume 63, 2018, pp. 433--452, 2018.

\bibitem{Howe2008}
G.~A. Howe and G.~Jander, ``{Plant Immunity to Insect Herbivores},'' \emph{Annu. Rev. Plant Biol.}, vol.~59, no. Volume 59, 2008, pp. 41--66, 2008.

\bibitem{Degen2004}
T.~Degen, C.~Dillmann, F.~Marion-Poll, and T.~C. Turlings, ``{High Genetic Variability of Herbivore-Induced Volatile Emission within a Broad Range of Maize Inbred Lines},'' \emph{Plant Physiol.}, vol. 135, no.~4, pp. 1928--1938, 2004.

\bibitem{Aartsma2017}
Y.~Aartsma, F.~J. J.~A. Bianchi, W.~van~der Werf, E.~H. Poelman, and M.~Dicke, ``{Herbivore-induced Plant Volatiles and Tritrophic Interactions Across Spatial Scales},'' \emph{New Phytol.}, vol. 216, no.~4, pp. 1054--1063, 2017.

\bibitem{pasquill1983atmospheric}
F.~Pasquill and F.~B. Smith, \emph{{Atmospheric Diffusion}}.\hskip 1em plus 0.5em minus 0.4em\relax New York: Ellis Horwood Chichester, 1983, vol. 437.

\bibitem{vet1992ecology}
L.~E. Vet and M.~Dicke, ``{Ecology of infochemical use by natural enemies in a tritrophic context},'' \emph{Annu. Rev. Entomol.}, vol.~37, no.~1, pp. 141--172, 1992.

\bibitem{Shiojiri2010}
K.~Shiojiri, R.~Ozawa, S.~Kugimiya, M.~Uefune, M.~van Wijk, M.~W. Sabelis, and J.~Takabayashi, ``{Herbivore-Specific, Density-Dependent Induction of Plant Volatiles: Honest or “Cry Wolf” Signals?}'' \emph{PLoS One}, vol.~5, no.~8, pp. 1--11, 2010.

\bibitem{Holopainen2013}
J.~K. Holopainen and J.~D. Blande, ``{Where do Herbivore-induced Plant Volatiles Go?}'' \emph{Front. Plant Sci.}, vol.~4, 2013.

\bibitem{Hamdan_InCel}
H.~Awan, R.~S. Adve, N.~Wallbridge, C.~Plummer, and A.~W. Eckford, ``{Modeling the Role of Inter-Cellular Communication in Modulating Photosynthesis in Plants},'' \emph{IEEE Trans. Mol. Biol. Multi-Scale Commun.}, vol.~7, no.~2, pp. 94--99, 2021.

\bibitem{Hamdan_ComPlant}
H.~Awan, K.~Zeid, R.~S. Adve, N.~Wallbridge, C.~Plummer, and A.~W. Eckford, ``{Communication in Plants: Comparison of Multiple Action Potential and Mechanosensitive Signals With Experiments},'' \emph{IEEE Trans. Nanobiosci.}, vol.~19, no.~2, pp. 213--223, 2020.

\bibitem{Hughes_plant}
A.~Hughes, C.~Faulkner, R.~J. Morris, and M.~Tomkins, ``{Intercellular Communication as a Series of Narrow Escape Problems},'' \emph{IEEE Trans. Mol. Biol. Multi-Scale Commun.}, vol.~7, no.~2, pp. 89--93, 2021.

\bibitem{11534370}
I.~Bekkari, M.~Magarini, and H.~Awan, ``{Modeling Plant Action Potentials Under Photoperiod Stress via Hodgkin–Huxley Dynamics},'' \emph{IEEE Trans. Mol. Biol. Multi-Scale Commun.}, vol.~12, pp. 654--661, 2026.

\bibitem{11140467}
I.~Bekkari, C.~De~Palo, and M.~Magarini, ``{Modular GrowBox Design for Precision Monitoring of Plant Bioelectrical Signals},'' in \emph{Proc. IEEE Int. Conf. Mach. Learn. Commun. Netw. (ICMLCN)}, 2025, pp. 1--4.

\bibitem{Unluturk_ETE}
B.~D. Unluturk and I.~F. Akyildiz, ``{An End-to-End Model of Plant Pheromone Channel for Long Range Molecular Communication},'' \emph{IEEE Trans. Nanobiosci.}, vol.~16, no.~1, pp. 11--20, 2017.

\bibitem{Imen_Plant}
I.~Bekkari, S.~Lombardo, A.~Coviello, and M.~Magarini, ``{Detecting Severe Plant Water Stress with Machine Learning in IoT-Enabled Chamber},'' in \emph{Proc. 7th Int. Balkan Conf. Commun. Netw. (BalkanCom)}, 2024, pp. 153--157.

\bibitem{Bilgen:fungi:2024}
F.~E. Bilgen and O.~B. Akan, ``{Mycorrhizal Fungi and Plant Symbiosis for Energy Harvesting in the Internet of Plants},'' in \emph{Proc. 11th ACM Int. Conf. Nanoscale Comput. Commun. (NANOCOM)}, 2024, p. 35–40.

\bibitem{su17052018}
R.~Durak, M.~Materowska, R.~Hadley, L.~Oosterhuis, T.~Durak, and B.~Borowiak-Sobkowiak, ``{The Role of Flower Strips in Increasing Beneficial Insect Biodiversity and Pest Control in Vineyards},'' \emph{Sustainability}, vol.~17, 2025.

\bibitem{agriculture12091470}
J.~Kowalska, M.~Antkowiak, and P.~Sienkiewicz, ``{Flower Strips and Their Ecological Multifunctionality in Agricultural Fields},'' \emph{Agriculture}, vol.~12, no.~9, 2022.

\bibitem{KORSMEYER1981211}
R.~W. Korsmeyer and N.~A. Peppas, ``{Effect of the morphology of hydrophilic polymeric matrices on the diffusion and release of water soluble drugs},'' \emph{J. Membr. Sci.}, vol.~9, no.~3, pp. 211--227, 1981.

\bibitem{Monin1954}
M.~Pahlow, M.~B. Parlange, and F.~Port{\'e}-Agel, ``{On Monin-Obukhov Similarity in the Stable Atmospheric Boundary Layer},'' \emph{Bound.-Layer Meteorol.}, vol.~99, no.~2, pp. 225--248, 2001.

\bibitem{Zippenfenig_Open-Meteo_com_Weather_API}
\BIBentryALTinterwordspacing
P.~Zippenfenig, ``{Open-Meteo.com Weather API}.'' [Online]. Available: \url{https://github.com/open-meteo/open-meteo}
\BIBentrySTDinterwordspacing

\bibitem{CEIApp}
{Fardad Vakilipoor, Robert Schober, Maximilian Sch\"{a}fer}, ``{Coverage Effectiveness Index (CEI) Analyzer},'' \url{https://dssjcrtqlvtxjcvlxk2s9j.streamlit.app/}, 2026, web-based application.

\bibitem{vakilipoor_2026_24157423}
\BIBentryALTinterwordspacing
F.~Vakilipoor, M.~Sch\"{a}fer, and R.~Schober, ``{CEI\_DATA: Coverage Effectiveness Index Simulation Results for MeSA-Based Molecular Communication Pest Control (Geisenheim, Erlangen, and Bruckm\"{u}hl, Germany)},'' 2026. [Online]. Available: \url{https://doi.org/10.5281/zenodo.24157423}
\BIBentrySTDinterwordspacing

\bibitem{Rowen2017}
E.~Rowen, M.~Gutensohn, N.~Dudareva, and I.~Kaplan, ``{Carnivore Attractant or Plant Elicitor? {M}ultifunctional Roles of Methyl Salicylate Lures in Tomato Defense},'' \emph{J. Chem. Ecol.}, vol.~43, no.~6, pp. 573--585, 2017.

\bibitem{Yi2016}
H.-S. Yi, Y.-R. Ahn, G.~C. Song, S.-Y. Ghim, S.~Lee, G.~Lee, and C.-M. Ryu, ``{Impact of a Bacterial Volatile 2,3-Butanediol on Bacillus subtilis Rhizosphere Robustness},'' \emph{Front. Microbiol.}, vol.~7, p. 993, 2016.

\bibitem{chromatography}
L.~Cai, J.~A. Koziel, and M.~E. O'Neal, ``{Studying Plant–Insect Interactions with Solid Phase Microextraction: Screening for Airborne Volatile Emissions Response of Soybeans to the Soybean Aphid, Aphis glycines Matsumura (Hemiptera: Aphididae)},'' \emph{Chromatography}, vol.~2, no.~2, pp. 265--276, 2015.

\bibitem{Fontana2011}
A.~Fontana, M.~Held, C.~A. Fantaye, T.~C. Turlings, J.~Degenhardt, and J.~Gershenzon, ``{Attractiveness of Constitutive and Herbivore-Induced Sesquiterpene Blends of Maize to the Parasitic Wasp {Cotesia marginiventris} (Cresson)},'' \emph{J. Chem. Ecol.}, vol.~37, no.~6, pp. 582--591, 2011.

\bibitem{Jianwei}
J.~Su, S.~Zhu, Z.~Zhang, and F.~Ge, ``{Effect of Synthetic Aphid Alarm Pheromone (E)-$\beta$-Farnesene on Development and Reproduction of Aphis gossypii (Homoptera: Aphididae)},'' \emph{J. Econ. Entomol.}, vol.~99, no.~5, pp. 1636 -- 1640, 2006.

\bibitem{Maillet2011}
F.~Maillet, V.~Poinsot, O.~André, V.~Puech-Pagès, A.~Haouy, M.~Gueunier, L.~Cromer, D.~Giraudet, D.~Formey, A.~Niebel, E.~A. Martinez, H.~Driguez, G.~Bécard, and J.~Dénarié, ``{Fungal Lipochitooligosaccharide Symbiotic Signals in Arbuscular Mycorrhiza},'' \emph{Nature}, vol. 469, no. 7328, pp. 58--63, 2011.

\bibitem{MERCER2020105279}
N.~H. Mercer, R.~T. Bessin, and J.~J. Obrycki, ``{Impact of Buckwheat and Methyl Salicylate Lures on Natural Enemy Abundance for Early Season Management of Melanaphis Sacchari (Hemiptera: Aphididae) in Sweet Sorghum},'' \emph{Crop Prot.}, vol. 137, p. 105279, 2020.

\bibitem{Ryu2003}
C.-M. Ryu, M.~A. Farag, C.-H. Hu, M.~S. Reddy, H.-X. Wei, P.~W. Paré, and J.~W. Kloepper, ``{Bacterial Volatiles Promote Growth in Arabidopsis},'' \emph{Proc. Natl. Acad. Sci. U.S.A.}, vol. 100, no.~8, pp. 4927--4932, 2003.

\bibitem{Olde2014}
G.~E.~D. Oldroyd, ``{Speak, Friend, and Enter: Signalling Systems That Promote Beneficial Symbiotic Associations in Plants},'' \emph{Nat. Rev. Microbiol.}, vol.~11, no.~4, pp. 252--263, 2013.

\bibitem{Dewhirst2010}
S.~Y. Dewhirst, J.~A. Pickett, and J.~Hardie, ``{Aphid Pheromones},'' \emph{Vitam. Horm.}, vol.~83, pp. 551--574, 2010.

\bibitem{SeberWild2005}
G.~A.~F. Seber and C.~J. Wild, \emph{{Nonlinear Regression}}, ser. Wiley Series in Probability and Statistics.\hskip 1em plus 0.5em minus 0.4em\relax Hoboken, NJ: Wiley, 2005.

\bibitem{ChorinMarsden1990}
A.~J. Chorin and J.~E. Marsden, \emph{{A Mathematical Introduction to Fluid Mechanics}}.\hskip 1em plus 0.5em minus 0.4em\relax New York: Springer Verlag, 1990.

\bibitem{Kellogg1967}
O.~D. Kellogg, ``{The Divergence Theorem},'' in \emph{{Foundations of Potential Theory}}.\hskip 1em plus 0.5em minus 0.4em\relax Berlin, Heidelberg: Springer, 1967, pp. 84--121.

\bibitem{BirdTransport}
R.~B. Bird, ``{Transport phenomena },'' \emph{Appl. Mech. Rev.}, vol.~55, no.~1, pp. R1--R4, 2002.

\bibitem{Stull1988}
R.~B. Stull, \emph{{An Introduction to Boundary Layer Meteorology}}, 1st~ed., ser. Atmospheric and Oceanographic Sciences Library.\hskip 1em plus 0.5em minus 0.4em\relax Dordrecht: Springer, 1988.

\bibitem{StephenBPope_2001}
S.~B. Pope, \emph{{Turbulent Flows}}.\hskip 1em plus 0.5em minus 0.4em\relax Cambridge: Cambridge University Press, 2000.

\bibitem{wmo2024guide}
{World Meteorological Organization (WMO)}, \emph{{Guide to Instruments and Methods of Observation}}, Geneva, 2024.

\bibitem{Gifford1961}
F.~A. Gifford, ``{Use of Routine Meteorological Observations for Estimating Atmospheric Dispersion},'' \emph{Nucl. Saf.}, vol.~2, pp. 47--51, 1961.

\bibitem{Hanna1982}
S.~R. Hanna, \emph{{Applications in Air Pollution Modeling}}.\hskip 1em plus 0.5em minus 0.4em\relax Dordrecht, Netherlands: Springer, 1982, pp. 275--310.

\bibitem{Vakilipoor2024}
F.~Vakilipoor, A.~N.~M. Ansari, L.~Barletta, G.~G. Gentili, and M.~Magarini, ``{The Method of Fictitious Negative Sources to Model Diffusive Channels With Absorbing Boundaries},'' \emph{IEEE Trans. Mol. Biol. Multi-Scale Commun.}, vol.~10, no.~3, pp. 442--454, 2024.

\bibitem{Suedzucker2021FlowerStrips}
{S\"{u}dzucker AG}, ``{Flower Strips and Their Impact on Biodiversity},'' \url{https://www.suedzucker.com/wp-content/uploads/2023/09/Suedzucker_Research_on_the_Impact_of_Flower_Strips_on_Biodiversity.pdf}, 2021, s\"{u}dzucker Research 2018--2020, in cooperation with the Institute for Agroecology and Biodiversity (ifab).

\bibitem{Tougeron2020}
K.~Tougeron, J.~Brodeur, C.~Le~Lann, and J.~van Baaren, ``{How climate change affects the seasonal ecology of insect parasitoids},'' \emph{Ecol. Entomol.}, vol.~45, no.~2, pp. 167--181, 2020.

\bibitem{Streamlit}
{Streamlit Inc.}, ``{Streamlit: A faster way to build and share data apps},'' \url{https://share.streamlit.io/}, 2026.

\bibitem{tennekes1972first}
H.~Tennekes and J.~L. Lumley, \emph{{A First Course in Turbulence}}.\hskip 1em plus 0.5em minus 0.4em\relax Cambridge, MA, USA: MIT Press, 1972.

\bibitem{Bird2002}
R.~B. Bird, W.~E. Stewart, and E.~N. Lightfoot, \emph{{Transport Phenomena}}, 2nd~ed.\hskip 1em plus 0.5em minus 0.4em\relax New York: John Wiley \& Sons, Inc., 2002.

\bibitem{Brutsaert1982}
W.~Brutsaert, \emph{{Evaporation into the Atmosphere: Theory, History and Applications}}, 1st~ed., ser. Environmental Fluid Mechanics.\hskip 1em plus 0.5em minus 0.4em\relax Dordrecht: Springer, 1982.

\bibitem{nasa_earthdata_albedo}
{NASA Earthdata}, ``{Albedo},'' \url{https://www.earthdata.nasa.gov/topics/land-surface/albedo}, 2026.

\bibitem{Brunt1932}
D.~Brunt, ``{Notes on Radiation in the atmosphere. I},'' \emph{Q. J. R. Meteorol. Soc.}, vol.~58, no. 247, pp. 389--420, 1932.

\bibitem{Bolton1980}
D.~Bolton, ``{The Computation of Equivalent Potential Temperature},'' \emph{Mon. Weather Rev.}, vol. 108, no.~7, pp. 1046 -- 1053, 1980.

\bibitem{AERMOD}
{U.S. Environmental Protection Agency}, ``{AERMOD Model Formulation},'' U.S. Environmental Protection Agency, Office of State Air Partnerships, Air Quality Assessment Division, Research Triangle Park, NC, Tech. Rep. EPA-454/B-26-003, 2026.

\bibitem{Foken2006}
T.~Foken, ``{50 Years of the Monin-Obukhov Similarity Theory},'' \emph{Bound.-Layer Meteorol.}, vol. 119, no.~3, pp. 431--447, 2006.

\bibitem{Obukhov1971}
A.~M. Obukhov, ``{Turbulence in an Atmosphere with a Non-uniform Temperature},'' \emph{Bound.-Layer Meteorol.}, vol.~2, no.~1, pp. 7--29, 1971.

\bibitem{wikipedia_gas_constant}
\BIBentryALTinterwordspacing
{Wikipedia}, ``{Gas Constant},'' 2026. [Online]. Available: \url{https://en.wikipedia.org/wiki/Gas_constant}
\BIBentrySTDinterwordspacing

\bibitem{Paulson1970}
C.~A. Paulson, ``{The Mathematical Representation of Wind Speed and Temperature Profiles in the Unstable Atmospheric Surface Layer},'' \emph{J. Appl. Meteorol.}, vol.~9, no.~6, pp. 857--861, 1970.

\bibitem{Hogstrom1988}
U.~H{\"o}gstr{\"o}m, ``{Non-dimensional Wind and Temperature Profiles in the Atmospheric Surface Layer: A Re-evaluation},'' \emph{Bound.-Layer Meteorol.}, vol.~42, no.~1, pp. 55--78, 1988.

\bibitem{Stohl2005}
A.~Stohl, C.~Forster, A.~Frank, P.~Seibert, and G.~Wotawa, ``{Technical note: The Lagrangian particle dispersion model FLEXPART version 6.2},'' \emph{Atmos. Chem. Phys.}, vol.~5, no.~9, pp. 2461--2474, 2005.

\bibitem{Holzworth1972}
G.~C. Holzworth, \emph{{Mixing Heights, Wind Speeds, and Potential for Urban Air Pollution Throughout the Contiguous United States}}.\hskip 1em plus 0.5em minus 0.4em\relax Washington, D.C.: US Government Printing Office, 1972.

\bibitem{Golder1972}
D.~Golder, ``{Relations among stability parameters in the surface layer},'' \emph{Bound.-Layer Meteorol.}, vol.~3, no.~1, pp. 47--58, sep 1972.

\end{thebibliography}

\end{document}